\documentclass[aps,prb,reprint,amsmath,amssymb,longbibliography,floatfix]{revtex4-2}
\usepackage{graphicx,bm,array}
\usepackage[dvipsnames]{xcolor}
\usepackage[normalem]{ulem}
\usepackage[colorlinks=true,allcolors=blue]{hyperref}

\newcommand{\bfo}{BiFeO$_3$}
\newcommand{\q}{\mathbf q}
\newcommand{\kvec}{\mathbf k}
\newcommand{\D}{\mathcal D}
\newcommand{\J}{\mathcal J}
\newcommand{\mub}{\mu_{\mathrm B}}
\newcommand{\Tr}{\operatorname{Tr}}

\newcommand{\JBa}{\widetilde J^{B}}
\newcommand{\JMa}{\widetilde J^{M}}

\allowdisplaybreaks[2]
\renewcommand{\colrule}{\noalign{\vskip 1pt\hrule height 0.4pt\vskip 2.5pt}}
\begin{document}

\title{Magnetic interactions and carrier-induced magnetic instabilities in BiFeO$_3$}
\author{Weiyi Xia}
\author{Cai-Zhuang Wang}
\author{Vladimir Antropov}
\affiliation{Ames National Laboratory, Ames, Iowa 50011, USA}
\begin{abstract}
We study the exchange interactions of BiFeO$_3$ and their dependence on carrier doping using self-consistent density functional calculations, rotational perturbation theory, and the inverse magnetic susceptibility. Electron and hole doping weaken the antiferromagnetic exchange while the Fe moments remain large. Self-consistent calculations show that added electrons weaken the exchange less than the rigid-band approximation predicts, and the rigid-band transverse instability disappears at the wavevectors studied. At high electron doping, however, a ferrimagnetic state with unequal Fe moments lies below the antiferromagnetic state with equal moments. Our model analysis traces the enhanced longitudinal spin response in the doped system mainly to charge transfer between the Fe sublattices, which screening strongly suppresses. In the insulating antiferromagnet, the exchange obtained from the inverse susceptibility depends critically on how the exchange field follows the moments. Rotating the Fe moments or the fields gives nearly the same coupling when each atomic field rotates rigidly. Even a small intersite term in the effective magnetic interaction then substantially raises the energy cost of relative rotations of the Fe sublattices compared with a site-local interaction.
\end{abstract}
\maketitle
\section{Introduction}
BiFeO$_3$ is a room-temperature multiferroic with ferroelectric polarization and antiferromagnetic order. The polar displacements and octahedral rotations in its rhombohedral $R3c$ structure affect the Fe--O--Fe exchange paths. The Fe moments form a G-type antiferromagnet with a long-period cycloidal modulation of the N\'eel vector \cite{sosnowska82}. The N\'eel temperature is about 640--650 K. Magnetic fields, strain and chemical substitution can alter the cycloid or favor a homogeneous canted state \cite{nagel,xu19,chou,cofilm}. Isotropic exchange, the Dzyaloshinskii--Moriya interaction (DMI) and magnetic anisotropy determine the relative energies of these states.

Neutron scattering has established the spin-wave dispersion across the Brillouin zone, the cycloid period and the low-energy excitation spectrum \cite{jeong12,matsuda,xu,jeong14}. First-principles calculations by Xu et al. relate isotropic and relativistic exchange to polar displacements and octahedral rotations \cite{xu19}. Their subsequent spin-spiral calculations describe the competition between frustrated exchange, DMI and anisotropy that stabilizes the cycloid \cite{xu21}. The neutron magnetic form factor also indicates spin polarization on oxygen through Fe--O hybridization \cite{xu}. Here we examine how these interactions depend on whether the exchange fields or the local moments are rotated.

Rotational perturbation theory (PT) \cite{rotpt} gives the energy change when the electronic exchange field is rotated. The inverse static susceptibility determines the energy change when the local moments are rotated with the remaining electronic variables allowed to respond \cite{susc,antropov,bruno}. Exchange calculated from rotations of the potential \cite{lkg,udvardi} is often used to describe moment dynamics, although the two types of rotations need not be equivalent. The inverse susceptibility also requires the interaction between the induced moments. This interaction is not known from the band structure alone, and a uniform spin rotation fixes only one combination of its elements. In \bfo\ the Fe moments are large and the magnon band is well separated from the electronic continuum, but hybridization with oxygen makes the exchange field nonlocal. We examine how the exchange depends on the variable that is rotated and on the assumed interaction, and we test the results against total energies of spin spirals and of collinear states calculated self-consistently for the same crystal and basis.

Chemical substitution in \bfo\ can change the carrier concentration, oxygen content, structure and exchange paths simultaneously \cite{chou,cofilm}. Added electrons can also localize on Fe with a local lattice expansion \cite{he16}. Here we keep the crystal structure fixed and consider homogeneous electron and hole doping. We first change the band occupations at fixed exchange field, which isolates the effect of filling, and then determine the doped states self-consistently. This separates the carrier dependence of the exchange from that of the Fe moment and shows when the two Fe sublattices become inequivalent.

Section~\ref{sec:method} describes the methods. Sections~\ref{sec:elec}--\ref{sec:dyn} concern the insulator without spin--orbit coupling, Sec.~\ref{sec:rel} the relativistic interactions and Sec.~\ref{sec:carriers} carrier doping. A separable magnetic model used to analyze the longitudinal response is given in Appendix~\ref{app:sep}.
\section{Method}\label{sec:method}
\subsection{Electronic structure}
The electronic structure is calculated with SIESTA \cite{siesta,siesta20} using the generalized gradient approximation of Perdew, Burke and Ernzerhof (PBE) \cite{pbe}, optimized norm-conserving pseudopotentials \cite{oncv} and a double-$\zeta$ polarized basis of localized atomic orbitals. The real-space integration cutoff is 200 Ry. The rhombohedral primitive cell ($a=5.586$~\AA, $\alpha=59.49^\circ$) contains two Bi, two Fe and six O atoms, with opposite Fe moments. A Hubbard term acts on the Fe $3d$ states with $U=4$ eV and zero Hund parameter unless stated otherwise.

Two sets of calculations are used. The first starts from the Hamiltonian, overlap and spin--orbit matrices distributed as the BiFeO$_3$ example of TB2J \cite{tb2j}, calculated on a $9^3$ Monkhorst--Pack mesh. We refer to it as the reference Hamiltonian. It is used for the dynamical and relativistic response and for the calculations at fixed exchange field. The second set consists of self-consistent calculations with the same structure, pseudopotentials and basis for $U=0$, 3, 4 and 5 eV, for the G-type and ferromagnetic states, and for doped states at $U=4$ eV. They use a $6^3$ mesh and an electronic temperature of 300 K. The self-consistent calculation at $U=4$ eV gives a gap of 2.195 eV and a Mulliken Fe moment of $4.277\,\mub$, compared with 2.180 eV and $4.277\,\mub$ for the reference Hamiltonian, and the nearest-neighbor exchange of the two agrees within 0.4\%--0.7\% for all definitions given below. The reference Hamiltonian therefore corresponds to PBE+$U$ with $U=4$ eV.

Doping of $x$ electrons per Fe is introduced self-consistently as a charge of $-2x$ electrons per cell with a uniform compensating background, at fixed lattice. We also calculate the local spin-density approximation (LSDA) without $U$, with the pseudopotentials generated for PBE.

We use the full 152-orbital basis (304 spinor components), orthogonalized by symmetric L\"owdin transformation of the overlap matrix. The response of the self-consistent Hamiltonians is calculated with the program JAMES \cite{JAMES}; for the reference Hamiltonian it reproduces the independently calculated exchange of Table~\ref{tab:static} to the digits given. For the nonrelativistic calculations with the reference Hamiltonian we retain the two collinear spin channels and omit the small transverse spin-dependent components of the Hamiltonian. In the relativistic calculations we add the separate spin--orbit coupling (SOC) operator, keeping it fixed relative to the lattice when the exchange field is rotated. The magnitude of the exchange splitting is then held fixed, and the rotated configurations are not self-consistent constrained-moment states.
\subsection{Magnetic susceptibility}
Let $P_a$ project onto the L\"owdin orbitals of atom $a$. The moment operator is $\hat M_a^\alpha=\mub P_a\sigma_\alpha$, where $\sigma_\alpha$ is a Pauli matrix. The conjugate field enters the Hamiltonian as $-\sum_{a\alpha}h_a^\alpha\hat M_a^\alpha$. The bare susceptibility is
\begin{align}
X^{0,\alpha\beta}_{ab}(\q,z)&=\frac{1}{N_k}\sum_{\kvec,nm}
\frac{f_{n\kvec}-f_{m,\kvec+\q}}{\epsilon_{m,\kvec+\q}-\epsilon_{n\kvec}-z}\nonumber\\[-2pt]
&\quad\times \langle n\kvec|\hat M_a^\alpha|m,\kvec+\q\rangle\nonumber\\
&\quad\times\langle m,\kvec+\q|\hat M_b^\beta|n\kvec\rangle .\label{bubble}
\end{align}
Here $z=\hbar\omega+i\eta$ and the cell-periodic Fourier convention uses lattice translations. At zero frequency the degenerate divided difference is evaluated as $-\partial f/\partial\epsilon$. This term includes the intraband contribution at $\q=0$ in the doped state. The interacting response in a projected adiabatic model with interaction $I$ is
\begin{equation}
K(\q,z)=X^{-1}(\q,z)=[X^0(\q,z)]^{-1}-I.\label{kernel}
\end{equation}
We denote the susceptibility by $X$ and its inverse by $K$; Ref.~\cite{susc} uses $X$ for the inverse response. All spin susceptibilities have units $\mub^2$/eV. SOC enters through the electronic eigenstates; we do not calculate an independent orbital-moment response.

For the collinear nonrelativistic Fe response, a diagonal transverse interaction is determined from the rotational sum rule, $I_a=([X^0_T(0,0)]^{-1}m)_a/m_a$, with signed Fe moments $m_a$. This choice makes a common rotation of the two sublattices a zero-frequency mode. The fitted value in the insulator is about 0.902 eV/$\mub^2$ (0.902 eV when moments are expressed numerically in units of $\mub$). This projected interaction does not determine the full DFT exchange-correlation kernel. With SOC we do not impose the Goldstone condition, since spin rotation relative to the lattice can cost energy.

For the static response we also integrate the Green functions over the occupied spectrum at zero electronic temperature \cite{zeller82,lkg,udvardi}. In the orthonormal representation used here let $G_{\kvec}(\zeta)=[\zeta-H(\kvec)]^{-1}$. Denote the combined site and spin index by $a$ and the corresponding moment vertex by $V_a$. For a counterclockwise contour $C$ enclosing the occupied poles but no unoccupied poles,
\begin{align}
 X^0_{ab}(\q,0)&=-\frac{1}{2\pi i}\oint_C d\zeta\, F_{ab}(\q,\zeta),\label{contour}\\
 F_{ab}(\q,\zeta)&=\frac{1}{N_k}\sum_{\kvec}\Tr\big[V_aG_{\kvec+\q}(\zeta)
 V_bG_{\kvec}(\zeta)\big].\nonumber
\end{align}
We use the vertices and Fourier phases of Eq.~\eqref{bubble}. The sign follows from the coupling $-h_a V_a$: differentiating the resolvent gives $\delta G=-G V_a G\,\delta h_a$. Taking residues in Eq.~\eqref{contour} gives the static divided difference $(f_n-f_m)/(\epsilon_m-\epsilon_n)$ of Eq.~\eqref{bubble}. In an insulator $\mu$ can be anywhere in the gap. All 304 bands enter the resolvent before projection onto the Fe orbitals.

The contour and band sum give the same insulating response. The integration tests and the metallic Fermi-surface contribution are described in Appendices~\ref{app:contour} and \ref{app:dope}. The susceptibility at finite frequency is calculated from Eq.~(\ref{bubble}).
\subsection{Exchange interactions}
We follow the definitions of rotational PT \cite{rotpt} and the susceptibility approach \cite{susc}. The bilinear energy is written as
\begin{equation}
E_{\rm pair}=-\frac12\sum_{i\ne j}\mathbf e_i^T\J_{ij}\mathbf e_j,\qquad |\mathbf e_i|=1,\label{pair}
\end{equation}
so negative isotropic exchange favors antiferromagnetism. The TB2J parameters, defined for the ordered-pair sum without $1/2$, are multiplied by two. For $\mathbf M_i=M_i\mathbf e_i$, choose a transverse frame $T_i$ with $\delta\mathbf e_i=T_i\delta\bm\theta_i$. The second derivative of the energy for fixed-length moment rotations is
\begin{align}
H^{M}_{ij} &= M_iM_j T_i^T K_{ij}(0)T_j\nonumber\\
&\quad-\delta_{ij}M_i(\mathbf e_i\cdot\mathbf g_i)\,1_2,\label{rot}\end{align}
where $\mathbf g_i=\partial F/\partial\mathbf M_i$ is zero at an unconstrained equilibrium. The diagonal term accounts for the second-order change of the moment components during a fixed-length rotation. The off-site blocks give the transverse interaction
\begin{equation}
T_i^T\J^M_{ij}T_j=-M_iM_jT_i^TK_{ij}(0)T_j.\label{jm}
\end{equation}
For a site-local interaction $I$ on the chosen projected moments, the off-site part of $K$ equals that of $[X^0]^{-1}$ \cite{antropov}. An interaction with nonlocal matrix elements contributes directly to the off-site blocks.

The field-rotation interaction $\J^B$ is calculated from the response to rotations of the frozen exchange splitting. For the relativistic comparison with $\J^M$ we use the transverse spin vertices with orbital factor $[B(\kvec)P_i+P_iB(\kvec+\q)]/2$, where $B=(H_\uparrow-H_\downarrow)/2$. The ligand fields are held fixed in this comparison. The wavevector-independent diagonal term does not contribute to off-site exchange or the small-$q$ differences.

In rotational PT, let $V_a=\partial H/\partial\theta_a$ for a transverse field rotation, with $a$ labeling the site and direction of rotation. The second angular derivative of the one-electron grand potential is
\begin{equation}
 H^B_{ab}=\left\langle\frac{\partial^2 H}{\partial\theta_a\partial\theta_b}\right\rangle-\Pi_{ab}(0),\label{pt}
\end{equation}
where $\Pi_{ab}$ is calculated with the rotational perturbations $V_a$ and $V_b$ in place of the moment operators in Eq.~(\ref{bubble}). Off-site angular derivatives give $J^B_{ij}$ after expressing the rotations in common spin axes. The bubble of the two field vertices is the magnetic RKKY form of the exchange, with the exchange splitting as the coupling at each end. The diagonal term is required for the anisotropy and spin-wave frequencies. The PT result refers to rotations of the electronic field; it is not in general the relaxed constrained-moment energy derivative.

For the site-local interaction and without SOC, Eq.~(\ref{jm}) reduces to $J^M_{ij}=-M_iM_jK_{ij}^{\perp}$, where $\perp$ denotes a transverse spin component. We obtain $K_{ij}$ by Fourier transformation of $K(\q,0)$. The short-range approximation (SRA) of Ref.~\cite{susc} retains the leading intersite term of the inverse. With $\ell_i=(X^0_{ii})^{-1}$ the leading off-site term is
\begin{equation}
\J^{M,\mathrm{SRA}}_{ij}=M_iM_j\ell_i X^0_{ij}\ell_j,\label{sra}
\end{equation}
for a local projected kernel. With SOC the local factors are matrices and must be multiplied in the indicated order before decomposing the exchange tensor.

The smallness of the intersite susceptibility, rather than small wavevector, controls this approximation. For a local exchange field and the additional approximation $\ell_i\simeq B_i/M_i$ in the same moment normalization, the formula becomes $B_i X^0_{ij}B_j$. The actual PT vertices involve the orbital-dependent exchange splitting. We do not identify this field expression with the full inverse susceptibility.

When additional moment components $L$ are allowed to respond, their effect must be included in the energy for the remaining Fe components $F$. The two limits for the bare response are $K_F^{\rm rel}=(X^0_{FF})^{-1}$ and
\begin{equation}
K_F^{\rm fix}=\big[X^0_{FF}-X^0_{FL}(X^0_{LL})^{-1}X^0_{LF}\big]^{-1}.
\label{fix}
\end{equation}
To obtain the ligand-screened magnetic response, one must instead eliminate ligand variables from the interacting $K$. In the latter case relaxation gives $K_{FF}-K_{FL}K_{LL}^{-1}K_{LF}$, provided $K_{LL}$ is stable and invertible. Variables already relaxed in the susceptibility must not be eliminated again. The two bare limits do not determine the interacting ligand contribution.

The interaction $I$ in Eq.~(\ref{kernel}) is not determined by the rotational sum rule alone. We compare two forms. In the first, used in Eqs.~(\ref{jm})--(\ref{sra}), $I$ is a number on each Fe site, so the exchange field of a site follows the moment of that site. In the second, the exchange field of each atom rotates as a whole, including its orbital dependence and the part extending over the bonds. For this case we use the vertices $B_a=\{P_a,B\}/2$ of all ten atoms, the response $\Pi_{ab}$ of these vertices, the mixed response $Y_{ab}$ of the moment $\hat M_a$ to the field rotation $B_b$, and the field expectation values $C_a$. The curvature for rotations of the atomic fields is
\begin{equation}
 h(\q)=C-\Pi(\q),\qquad \textstyle\sum_b h_{ab}(0)=0 .\label{hfield}
\end{equation}
Its Fe--Fe block gives $J^B$. If the ligand fields $L$ also rotate and their angles minimize the energy, the Fe curvature is
\begin{equation}
 \widetilde h_{FF}=h_{FF}-h_{FL}h_{LL}^{-1}h_{LF},\label{hrel}
\end{equation}
and we denote the corresponding exchange by $\JBa$. If instead the directions of the moments are prescribed, elimination of the field angles gives, with $Z=(X^0)^{-1}$,
\begin{equation}
 \widetilde K=Z-ZY\big[h+Y^\dagger ZY\big]^{-1}Y^\dagger Z ,\label{krigid}
\end{equation}
which is the inverse of $X^0+Yh^{-1}Y^\dagger$. The ligand moments are free when
\begin{equation}
 \widetilde K_{FF}^{\rm rel}=\widetilde K_{FF}-\widetilde K_{FL}\widetilde K_{LL}^{-1}\widetilde K_{LF}.\label{krel}
\end{equation}
The exchange $\JMa_{ij}=-M_iM_j\widetilde K^{\rm rel}_{ij}$ describes moment rotations with the same exchange-field vertices as in $J^B$ and $\JBa$. Thus $J^B$, $\JBa$ and $\JMa$ share the assumption that the field of an atom rotates rigidly and differ in the variables that are held fixed, while $J^M$ assumes a site-local interaction.
\subsection{Spin spirals and total energies}
For a planar spiral superimposed on the G-type order, the Heisenberg energy per Fe relative to $\q=0$ is
\begin{equation}
 \Delta E(\q)=\frac12\sum_j\sigma_jJ_{0j}\left[1-\cos(\q\cdot\mathbf d_j)\right],\label{spiral}
\end{equation}
where $\mathbf d_j$ is the vector to site $j$ and $\sigma_j=1$ ($-1$) for the same (opposite) sublattice. The stiffness $A$ is defined by $\Delta E=\frac12Aq^2$ at small $q$. We compare Eq.~(\ref{spiral}) with self-consistent noncollinear calculations that use the generalized Bloch theorem, without SOC, for wavevectors $(-\delta,\delta,0)$ in reciprocal-lattice units, that is, along $[1\bar10]$. A $4^3$ mesh is used. The moments of all atoms and the relative angle of the two Fe moments are free, and the energy is converged to $5\times10^{-6}$ eV. Noncollinear calculations with the Hubbard term are not available in the code used, so the spirals are limited to PBE and LSDA. For $U\ne0$ we use the energy difference between the ferromagnetic (FM) and G-type antiferromagnetic (AFM) states, which equals $-J_{12}(\Gamma)$ per Fe in a Heisenberg model, where $J_{12}(\Gamma)$ is the sum of exchange with all sites of the other sublattice.
\section{Electronic structure and local moments}\label{sec:elec}
Table~\ref{tab:U} gives the self-consistent gaps and Fe moments. At $U=4$ eV the gap is 2.195 eV and the L\"owdin moments are $\pm4.141\,\mub$ on Fe and about $0.05\,\mub$ on oxygen; the nonorthogonal Mulliken population gives $4.277\,\mub$ on Fe. Without $U$ the gap is 1.07 eV and the L\"owdin moment is $3.78\,\mub$. The measured ordered moments range from $3.9(2)\,\mub$ at 5 K to a reported saturated moment of $4.34\,\mub$ \cite{xu,matsuda}. These values are consistent with large Fe moments, although the neutron moment and the local orbital population need not be identical. For the reference Hamiltonian the gap is about 2.15 eV with SOC. This one-electron gap differs in meaning from the optical gap of 2.74 eV measured in epitaxial films \cite{ihlefeld}. The FM state is an insulator with $10\,\mub$ per cell for $U\ge3$ eV. Without $U$ it is metallic and its total moment is reduced to $8.7\,\mub$ in PBE and $7.0\,\mub$ in LSDA.
\begin{table}[t]
\caption{Self-consistent gaps (eV) and Fe moments ($\mub$) of undoped \bfo\ in PBE+$U$. The AFM moment is given from L\"owdin and Mulliken populations, the FM moment from Mulliken populations. A negative gap denotes band overlap.}\label{tab:U}
\begin{ruledtabular}\begin{tabular}{rrrrrr}
&\multicolumn{2}{c}{Gap}&\multicolumn{3}{c}{$M_{\rm Fe}$}\\
$U$ (eV)&AFM&FM&AFM, L&AFM, M&FM, M\\\colrule
0&1.066&$-0.098$&3.779&3.908&3.838\\
3&1.981&0.776&4.077&4.212&4.363\\
4&2.195&1.166&4.141&4.277&4.410\\
5&2.388&1.546&4.197&4.335&4.456\\
\end{tabular}\end{ruledtabular}
\end{table}

The spin-dependent Fe--O hybridization is important for the interatomic exchange. The neutron intensity is better described by a form factor that includes oxygen than by an ionic Fe form factor \cite{xu}. The magnon band lies well below the spin-flip electron--hole continuum, so low-energy spin waves in the insulator can be compared with those of a spin Hamiltonian without overlap with the electronic excitations.
\section{Isotropic exchange in the insulator}\label{sec:iso}
\subsection{Exchange from field and moment rotations}
\begin{table*}[t]
\caption{Isotropic Fe--Fe exchange (meV) of the reference Hamiltonian in the G-type state. The coordination $z_R$ is per Fe, and each bond is counted once. The distances $R=5.543,5.586$~\AA\ and $6.797,6.867$~\AA\ are the rhombohedrally split pseudocubic face-diagonal and body-diagonal shells, respectively. ``TB2J split SOC'' and ``TB2J merged'' denote the TB2J results obtained with separate spin--orbit matrices and by merging the exchange parameters from three rotated structures \cite{tb2j}. $J^B$: rotation of the Fe exchange fields; $\JBa$: rotation of all atomic fields with relaxed ligand angles; $\JMa$: rotation of Fe moments with rigid atomic fields; $J^M$: rotation of Fe moments with a site-local interaction. The next column holds the non-Fe spin components fixed in the bare response, and SRA is the short-range approximation to $J^M$. All response calculations use a $4^3$ mesh.}
\label{tab:static}
\begin{ruledtabular}\begin{tabular}{rrrrrrrrrr}
$R$ (\AA)&$z_R$&TB2J split SOC&TB2J merged&$J^B$&$\JBa$&$\JMa$&$J^M$&$J^M$, fixed ligands&SRA\\\colrule
3.934&6&$-53.961$&$-53.544$&$-38.937$&$-43.620$&$-43.724$&$-15.755$&$-18.000$&$-15.757$\\
5.543&6&$-1.694$&$-1.484$&$-1.257$&$-1.199$&$-1.251$&$-0.302$&$-1.475$&$-0.271$\\
5.586&6&$-0.342$&$-0.044$&$-0.238$&$-0.232$&$-0.280$&0.470&$-0.303$&0.501\\
6.797&6&$-0.226$&$-0.264$&$-0.252$&$-0.101$&$-0.107$&0.058&$-0.585$&0.058\\
6.867&2&0.208&0.146&0.096&0.165&0.170&0.374&0.124&0.371\\
\end{tabular}\end{ruledtabular}
\end{table*}

The largest interaction is the antiferromagnetic exchange between nearest-neighbor (NN) Fe sites (Table~\ref{tab:static}). The isotropic TB2J exchange matrix has its maximum eigenvalue at $\Gamma$ for a staggered sublattice eigenvector, consistent with G-type order. At $\Gamma$ the bare transverse response of the two Fe sublattices is
\begin{equation}
X^0_T=\begin{pmatrix}1.10172&-0.00664\\-0.00664&1.10172\end{pmatrix}\ \mub^2/\mathrm{eV}.
\end{equation}
The intersublattice response is small compared with the diagonal response. The SRA therefore reproduces the NN exchange from direct inversion, although it is less accurate for the weak second-neighbor interactions, and higher orders in the intersite susceptibility do not explain the differences between the definitions.

The NN exchange is $-38.9$ meV when the Fe fields rotate and $-43.6$ meV when all atomic fields rotate. Rotating the Fe moments with rigid atomic fields gives $-43.7$ meV. At $U=4$ eV the restoring energies obtained from Eqs.~(\ref{hrel}) and (\ref{krel}) differ by at most 0.2\% at all nonzero wavevectors of the $4^3$ mesh. Prescribing moments instead of fields thus changes little once the field of each atom rotates rigidly. A model with two magnetic groups, each containing one Fe atom and its ligands, leads to the same conclusion (Appendix~\ref{app:sep}). With a site-local interaction the NN exchange is only $-15.8$ meV, and the first two second-neighbor interactions have opposite signs. The effective interaction of the Fe moments in the rigid-field description has an intersite part of only about 1\% of the local part, but it changes the energy of a relative rotation of the sublattices by a factor of three, because this energy is a small difference of large terms. The choice between $J^M$ and the other three quantities is therefore not a question of accuracy within one approximation. It depends on how the exchange field follows the moments.

Fixing the ligand moments in the bare response increases the magnitude of $J_1^M$ by 14\% and changes the sign of one second-neighbor interaction. The weak body-diagonal interactions do not reproduce the antiferromagnetic body-diagonal coupling inferred from the neutron dispersion (Sec.~\ref{sec:dyn}).

\begin{table}[t]
\caption{Dependence on $U$: nearest-neighbor exchange $J_1$ (meV), stiffness $A$ along $[1\bar10]$ (meV \AA$^2$) from the exchange on a $4^3$ mesh, and the FM--AFM energy difference (meV per Fe) from $-J_{12}(\Gamma)$ and from total energies. The LSDA and PBE ferromagnets are metallic with reduced moments.}\label{tab:J1U}
\begin{ruledtabular}\begin{tabular}{lrrrrr}
&LSDA&PBE&\multicolumn{3}{c}{PBE+$U$}\\
&&&3 eV&4 eV&5 eV\\\colrule
$J_1^B$&$-48.04$&$-48.78$&$-42.00$&$-39.08$&$-36.27$\\
$\JBa_1$&$-47.60$&$-50.47$&$-46.17$&$-43.93$&$-41.73$\\
$\JMa_1$&$-51.05$&$-52.95$&$-46.59$&$-44.04$&$-41.64$\\
$J_1^M$&$-38.60$&$-36.36$&$-20.51$&$-15.82$&$-11.73$\\\colrule
$A$, $J^B$&873&851&656&598&546\\
$A$, $\JBa$&868&884&724&674&630\\
$A$, $\JMa$&869&884&723&674&630\\
$A$, $J^M$&670&618&330&255&191\\
$A$, spirals&650&555&--&--&--\\\colrule
$E_{\rm FM}-E_{\rm AFM}$, $J^B$&295.2&298.3&255.0&237.0&219.7\\
\quad $\JBa$&290.4&306.7&278.9&265.0&251.4\\
\quad $\JMa$&311.0&321.6&281.5&265.8&251.0\\
\quad $J^M$&236.4&221.5&123.0&94.1&68.9\\
\quad total energy&252.4&379.4&289.6&256.5&228.8\\
\end{tabular}\end{ruledtabular}
\end{table}

\begin{figure*}[t]
\includegraphics[width=\textwidth]{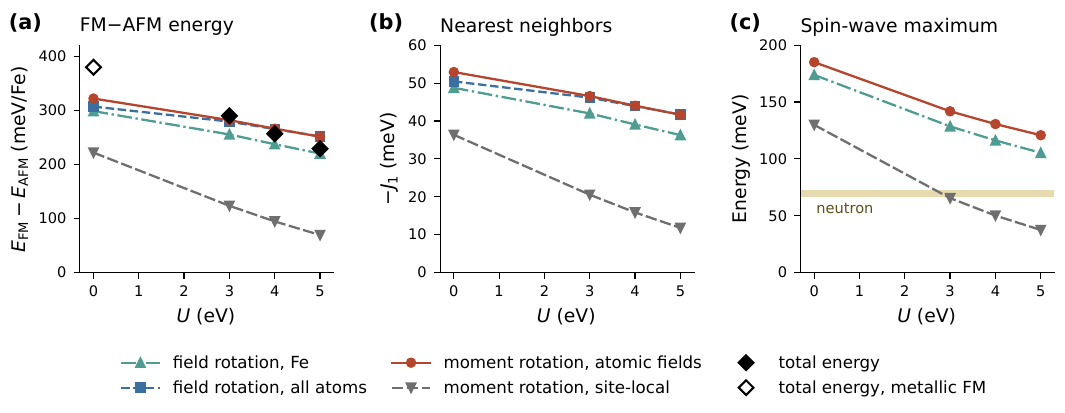}
\caption{Undoped G-type \bfo\ as a function of $U$. (a) Energy of the FM state relative to the AFM state: total energies (diamonds; open where the FM state is metallic with a reduced moment) and $-J_{12}(\Gamma)$ from the four definitions of exchange. (b) NN exchange. (c) Maximum of the adiabatic spin-wave spectrum for $S=M_{\rm Fe}/2$; the band shows the range of the neutron fits in Table~\ref{tab:exp}. Field rotation of Fe and of all atoms denote $J^B$ and $\JBa$; moment rotation with atomic fields and with a site-local interaction denote $\JMa$ and $J^M$.}\label{fig:U}
\end{figure*}

Table~\ref{tab:J1U} and Fig.~\ref{fig:U} show the dependence on $U$. All definitions give a weaker exchange with increasing $U$, but at different rates. The ratio $J_1^M/\JMa_1$ is 0.76 in LSDA, 0.69 in PBE, and 0.44, 0.36 and 0.28 for $U=3$, 4 and 5 eV. The site-local and rigid-field descriptions are thus moderately different without a Hubbard term and differ by a factor of about three at $U=4$ eV.

\subsection{Comparison with total energies}\label{sec:etot}
\begin{figure*}[t]
\includegraphics[width=0.96\textwidth]{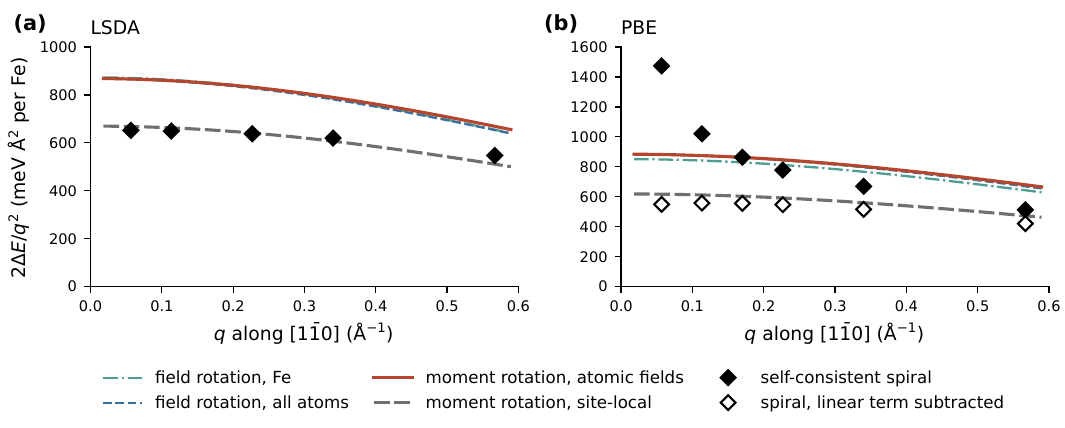}
\caption{Energy of spin spirals of the G-type order without a Hubbard term, plotted as $2\Delta E/q^2$ per Fe, in (a) LSDA and (b) PBE. Filled diamonds are self-consistent calculations; lines are Eq.~(\ref{spiral}) with the exchange of the four definitions, named as in Fig.~\ref{fig:U}. Open diamonds in (b) are the self-consistent values after subtraction of the linear term $c|q|$ with $c=26.2$ meV \AA.}\label{fig:spiral}
\end{figure*}
\begin{table}[t]
\caption{Self-consistent spiral energies per Fe (meV) for $\q=(-\delta,\delta,0)$ and the ratio of these energies to Eq.~(\ref{spiral}) with the exchange of each definition. $|q|$ is in \AA$^{-1}$.}\label{tab:spiral}
\begin{ruledtabular}\begin{tabular}{rrrrrrr}
$\delta$&$|q|$&$\Delta E$&$J^B$&$\JBa$&$\JMa$&$J^M$\\\colrule
\multicolumn{7}{c}{LSDA}\\
0.025&0.057&1.047&0.75&0.75&0.75&0.98\\
0.050&0.113&4.170&0.75&0.76&0.76&0.98\\
0.100&0.227&16.391&0.77&0.77&0.77&1.00\\
0.150&0.340&35.831&0.79&0.79&0.78&1.02\\
0.250&0.567&87.894&0.84&0.84&0.82&1.07\\\colrule
\multicolumn{7}{c}{PBE}\\
0.025&0.057&2.368&1.74&1.67&1.67&2.39\\
0.050&0.113&6.551&1.21&1.17&1.17&1.67\\
0.075&0.170&12.481&1.04&1.00&1.00&1.43\\
0.100&0.227&19.988&0.96&0.92&0.92&1.32\\
0.150&0.340&38.704&0.87&0.84&0.83&1.20\\
0.250&0.567&82.233&0.80&0.77&0.75&1.08\\
\end{tabular}\end{ruledtabular}
\end{table}

The spirals provide an independent test of the exchange without a Hubbard term (Fig.~\ref{fig:spiral} and Table~\ref{tab:spiral}). In LSDA the energy is quadratic at small $q$, with $2\Delta E/q^2=652$ and 649 meV \AA$^2$ at the two smallest wavevectors. The site-local interaction gives a stiffness of 670 meV \AA$^2$. It follows the self-consistent energies within 2.5\% up to $\delta=0.15$, where the angle between nearest neighbors is changed by $54^\circ$, and within 7\% at $\delta=0.25$. The three rigid-field results give 868--873 meV \AA$^2$ and overestimate the spiral energies by 19\%--34\%.

In PBE the energy is not quadratic at small $q$. The three smallest wavevectors are described by $\Delta E=c|q|+\frac12Aq^2$ with $c=26.2$ meV \AA\ and $A=555$ meV \AA$^2$. A $6^3$ mesh changes the energies at $\delta=0.05$ and 0.10 by 0.5\%. The corresponding linear coefficient in LSDA is only 0.15 meV \AA, so the linear term originates in the gradient correction. A possible source is the use of a local spin axis in the noncollinear gradient correction: near the surfaces on which the magnetization of an antiferromagnet changes sign, a small transverse spiral component changes this axis abruptly. We have not tested this explanation. After subtraction of the linear term the PBE stiffness is 10\% below the site-local value of 618 meV \AA$^2$ and well below the rigid-field values of 851--884 meV \AA$^2$. At the largest wavevector, where the linear term matters less, the total spiral energy is 8\% above the site-local result and 20\%--25\% below the rigid-field results. Both functionals therefore support the site-local interaction. This is expected for a semilocal functional, in which the exchange field at each point follows the local magnetization.

Spin spirals of \bfo\ were calculated previously in the local density approximation by Xu et al. \cite{xu21}. Their fitted NN exchange of $-27.8$ meV, for a sum that includes both orders of a pair, corresponds to $-55.6$ meV in the convention of Eq.~(\ref{pair}). It is similar to our rigid-field LSDA values. Their effective curvature near the G-type state, 11.8 meV, corresponds with the same counting to a stiffness of about 370 meV \AA$^2$, which is smaller than our direct result of 650 meV \AA$^2$. Their value combines seven exchange shells with strong cancellation, and the two calculations differ in the basis and the relaxed structure. We have not identified the origin of the difference. The comparison between definitions in Table~\ref{tab:spiral} uses the same Hamiltonian and structure throughout and does not depend on it.

With the Hubbard term only the collinear energies are available. For $U=3$, 4 and 5 eV both states are insulating with the full moment. The FM--AFM energy difference is then within 4\%--12\% of $J^B$ and within 3\%--10\% of $\JBa$ and $\JMa$, but exceeds the site-local result by factors of 2.4, 2.7 and 3.3 (Table~\ref{tab:J1U}). Without $U$ the FM state does not have the full moment, and the comparison is not meaningful. The FM--AFM difference probes a rotation by $180^\circ$ and not the curvature at small angles. It is nevertheless difficult to reconcile with the site-local value at $U=4$ eV, since the energy of an insulator with nearly rigid moments would have to exceed the Heisenberg extrapolation of its small-angle curvature by a factor of 2.7.

A consistent interpretation of both tests is that the semilocal part of the exchange field follows the local magnetization, while the Hubbard part is tied to the occupation matrix of the $3d$ shell and rotates with it as a whole. The two forms of the interaction treat the entire field in one way or the other. We regard this as a hypothesis. It can be tested by spin spirals with noncollinear PBE+$U$, for which the predicted stiffness at $U=4$ eV is 255 meV \AA$^2$ with the site-local interaction and 598--674 meV \AA$^2$ with rigid fields.

Four-state energy mapping gives $j_1=6.06$ meV at $U=4$ eV with $S=5/2$ \cite{xu19}. If the factor $1/2$ in that Hamiltonian compensates for counting each pair twice, this corresponds to $-37.9$ meV in our convention. The self-consistent FM--AFM difference at $U=4$ eV divided by six neighbors is $-42.8$ meV.
\section{Dynamical susceptibility and spin waves}
\label{sec:dyn}
In an antiferromagnet, the precession of the two sublattices is coupled. The spin-wave frequencies are determined by the zeros of the inverse transverse susceptibility, rather than by a static exchange matrix alone. In the insulator we write
\begin{align}
X^0(\q,z)&=X^0(\q,0)+zX_1(\q)+z^2X_2(\q)+\cdots,\\
0&=\det K_T(\q,z),\qquad z=\hbar\omega .\label{pole}
\end{align}
The calculations in this section use the reference Hamiltonian and, for the moment response, the site-local interaction. We calculate the two frequency-dependent coefficients from the electronic transitions. The frequency-odd term describes the coupled precession of the sublattices. For field rotations we use $C-\Pi(z)$, retaining the diagonal angular derivative $C$ in Eq.~(\ref{pt}). In this dynamical calculation the ligand fields rotate with nearby Fe fields of the same moment sign.
\begin{figure*}[t]
\includegraphics[width=0.90\textwidth]{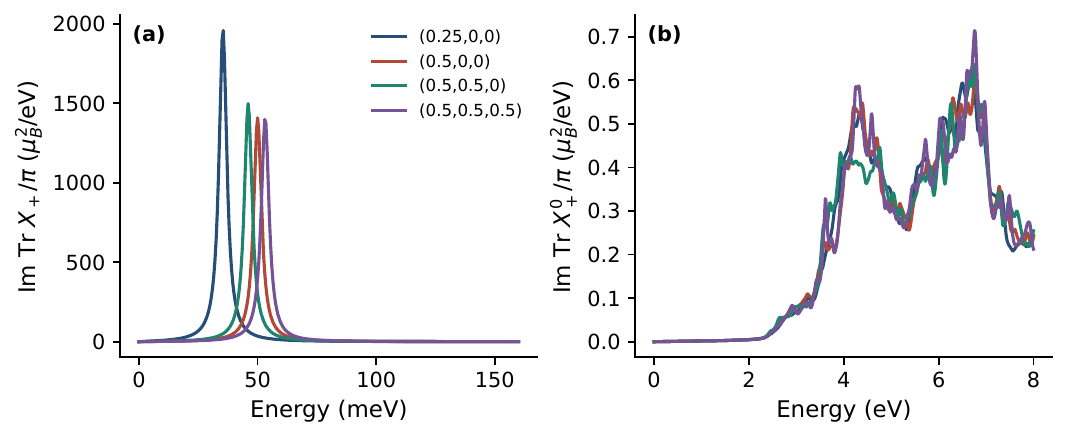}
\caption{Transverse magnetic susceptibility of undoped BiFeO$_3$ without SOC. (a) Collective excitations of the Fe-site interacting response and (b) the bare electron--hole (Stoner) spectrum. Wavevectors are given in rhombohedral reciprocal coordinates; the legend in (a) also applies to (b). The spectra are evaluated with broadenings of 2 and 50 meV, respectively; the pole energies are calculated independently.}\label{fig:spectra}
\end{figure*}

The collective peaks disperse from zero at the antiferromagnetic zone center to approximately 50 meV at $(1/2,0,0)$ and 53 meV at $(1/2,1/2,1/2)$ in the rhombohedral reciprocal basis (Fig.~\ref{fig:spectra}). The independent-electron spin-flip (Stoner) continuum lies at much higher energies [Fig.~\ref{fig:spectra}(b)]. The insulating gap prevents magnon decay into low-energy electron--hole pairs in this model. The frequency-even part of NN exchange changes by only 0.002 meV between zero and 100 meV. The weak frequency dependence of the exchange is consistent with a Heisenberg description of the dispersion, but the frequency-dependent precession terms must still be retained.

A two-shell Heisenberg fit to the inverse-response poles gives $J_1^\omega=-22.69$ and $J_2^\omega=-0.77$ meV with $S=5/2$; the field-rotation poles give $-52.80$ and $-2.25$ meV. The root-mean-square deviations of both fits from the calculated dispersions are below 1 meV. We estimate the antiferromagnetic spin-wave velocity from these fits. For an ideal pseudocubic NN--NNN model with lattice spacing $a$ and antiferromagnetic $j_n=|J_n^\omega|$, the long-wavelength dispersion $E(q)=\hbar v q$ has
\begin{equation}
\hbar v=\frac{a}{S}\sqrt{12j_1(j_1-4j_2)}.\label{velocity}
\end{equation}
With $a=3.96$ \AA, the slopes are about 116 and 264 meV \AA\ for the inverse and field-rotation pole fits, respectively. The Jeong and Matsuda neutron-fit parameters give about 165 meV \AA. These are estimates from the fitted dispersions in the cubic approximation, not a direct evaluation of the small-$q$ dynamical response in the rhombohedral structure. In contrast with the quadratic dispersion of a ferromagnet, the acoustic antiferromagnetic dispersion is linear; its velocity depends on both the spatial restoring energy and the uniform dynamical response \cite{rotpt,susc}.
\begin{table*}[t]
\caption{Neutron-scattering exchange fits and their frequency-equivalent unit-vector parameters. The raw $j_n$ are positive for antiferromagnetic exchange. $c$ is the number of appearances of a bond in the experimental Hamiltonian and $s$ the spin length entering the fitted linear dispersion. The parameters $J_n^{\mathrm{eq}}=-c S_0 s j_n$ yield the same frequencies with the common reference spin $S_0=5/2$ and Eq.~(\ref{pair}); they are not measurements of a static angular energy derivative. All exchange entries and sampled maxima are in meV.}
\label{tab:exp}
\begin{ruledtabular}\begin{tabular}{lrrrrrrrrr}
Study&$c$&$s$&$j_1$&$j_2$&$j_3$&$J_1^{\rm eq}$&$J_2^{\rm eq}$&$J_3^{\rm eq}$&$E_{\rm max}$\\\colrule
Jeong et al.~\cite{jeong12}, 300 K&1&$\sqrt{8.75}$&4.38&0.15&--&$-$32.39&$-$1.11&--&72.41\\
Matsuda et al.~\cite{matsuda}, 200 K&1&2.05&6.48&0.29&--&$-$33.21&$-$1.49&--&72.57\\
Xu et al.~\cite{xu}, 5 K&2&2.5&2.17&0.11&0.29&$-$27.13&$-$1.38&$-$3.63&70.10\\
Xu et al.~\cite{xu}, 300 K&2&2.5&1.90&0.05&0.30&$-$23.75&$-$0.63&$-$3.75&66.00\\
\end{tabular}\end{ruledtabular}
\end{table*}
\begin{figure*}[t]
\includegraphics[width=0.80\textwidth]{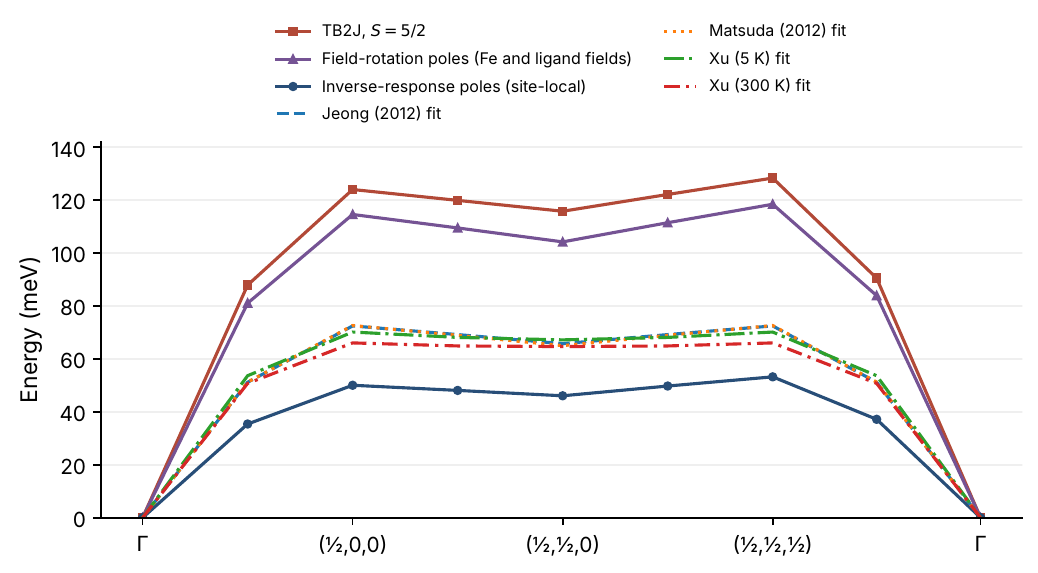}
\caption{Magnon energies from the nonrelativistic electronic response of the reference Hamiltonian and TB2J, compared with spin-wave curves reconstructed from three neutron-scattering studies (four fits). All model curves use the same rhombohedral bond geometry, with the two face-diagonal shells and the two body-diagonal shells grouped for the experimental fits. The lines are guides between sampled $4^3$ wavevectors, not digitized experimental points. The cycloidal folding and relativistic gap are omitted in this comparison.}\label{fig:disp}
\end{figure*}

The neutron fits employ different spin lengths and pair counting (Table~\ref{tab:exp}); we compare the frequencies in the same cell geometry. The inverse-response bandwidth with the site-local interaction, 53.2 meV, is below the measured 72.5 meV, whereas the field-rotation and TB2J bandwidths, 118.4 and 128.2 meV, are too large (Fig.~\ref{fig:disp}). The calculated exchange lacks the substantial antiferromagnetic body-diagonal interaction in the fit by Xu et al.~\cite{xu}. The exchange extracted from spin-wave frequencies is not an independent measurement of the static magnetic energy. Appendix~\ref{app:dyn} gives the spin normalization and the dispersion comparison in more detail.

\begin{figure}[t]
\includegraphics[width=\columnwidth]{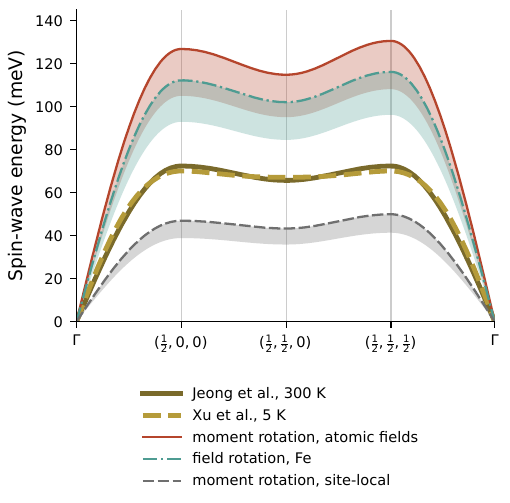}
\caption{Adiabatic spin waves of the self-consistent G-type state at $U=4$ eV and the dispersions of two neutron fits \cite{jeong12,xu} in the same geometry. Each shaded band extends from $S=M_{\rm Fe}/2=2.07$ (upper line) to $S=5/2$. The definitions of exchange are named as in Fig.~\ref{fig:U}.}\label{fig:sw4}
\end{figure}

Figure~\ref{fig:sw4} shows linear spin waves for the static exchange of the self-consistent Hamiltonian at $U=4$ eV. The maximum energy is 108--131 meV for $\JMa$, 96--116 meV for $J^B$ and 41--50 meV for $J^M$, where the range corresponds to spin lengths between 5/2 and half the calculated Fe moment. These values are close to the dynamical results above. The neutron value lies between the two descriptions of the interaction for $U=4$ and 5 eV [Fig.~\ref{fig:U}(c)]. An interaction that is partly local and partly rigid would shift the calculated energies in the right direction, but the present calculations do not determine its form. The better agreement of the site-local poles with experiment is thus not a justification of that interaction in PBE+$U$: at the same $U$ it does not describe the FM--AFM energy difference.

An attempt to determine separate local interactions from the rotational sum rule on all ten atoms gives negative modes associated with Bi. The rotational sum rule fixes the energy of a common spin rotation but does not determine the other restoring energies. We therefore use the Fe-only local interaction for the collective response. It is not a complete interacting DFT susceptibility.
\section{Relativistic magnetic interactions}\label{sec:rel}
\subsection{Dzyaloshinskii--Moriya and symmetric exchange}
The relativistic calculations use the reference Hamiltonian. The moment response is evaluated with the site-local interaction, and the superscript $M$ refers to this case. The polar crystal and tilted FeO$_6$ octahedra permit antisymmetric exchange. Different spatial combinations of the DMI favor a cycloid of the N\'eel vector and homogeneous canting, respectively. Symmetric anisotropic exchange and single-ion anisotropy select the plane of spin rotation and influence the low-energy excitation spectrum. We use the transverse exchange tensor of Ref.~\cite{susc} and the field rotations of Ref.~\cite{rotpt}. For each bond the bilinear energy is
\begin{equation}
E_{ij}=-J_{ij}^{\rm iso}\mathbf e_i\cdot\mathbf e_j-\mathbf D_{ij}\cdot(\mathbf e_i\times\mathbf e_j)-\mathbf e_i^T\Gamma_{ij}\mathbf e_j.
\end{equation}
For a bilinear interaction the tensor decomposes into $\J_{ij}=J_{ij}^{\rm iso}1_3+\J_{ij}^{A}+\Gamma_{ij}$, where $\J^A=(\J-\J^T)/2$ and $\Gamma=(\J+\J^T)/2-J^{\rm iso}1_3$. With the pair energy $-\mathbf D_{ij}\cdot(\mathbf e_i\times\mathbf e_j)$, the signs are fixed by $D_{ij}^z=(\J_{ij}^{xy}-\J_{ij}^{yx})/2$, and cyclic permutations. In a collinear reference with moments along $z$, Eq.~(\ref{jm}) determines
\begin{align}
D_{ij}^{z,M}&=-\frac{M_iM_j}{2}(K_{ij}^{xy}-K_{ij}^{yx}),\\
\Gamma_{ij}^{xy,M}&=-\frac{M_iM_j}{2}(K_{ij}^{xy}+K_{ij}^{yx}).\label{dm}
\end{align}
The difference of the transverse diagonal elements of $\J$ determines $\Gamma^{xx}-\Gamma^{yy}$. Static reciprocity gives $K_{ji}=K_{ij}^T$ and hence $\mathbf D_{ji}=-\mathbf D_{ij}$ for a common tensor in crystal coordinates. To obtain the components inaccessible in one transverse response, we calculate responses with the exchange splitting along $x$, $y$ and $z$. In reconstructing the tensor we average the diagonal components obtained from two references and use their differences to test whether the same tensor describes both states. We do not substitute the longitudinal response of one state for the missing transverse components.

\begin{table}[t]
\caption{Undoped relativistic exchange tensors reconstructed from three axial references on the $4^3$ mesh. The values (meV) are shell means, with the vector and symmetric tensor norms averaged over bonds. The last column is the mean maximum discrepancy between redundant diagonal components.}\label{tab:rel}
\begin{ruledtabular}\begin{tabular}{rrrrr}
$R$ (\AA)&$J^{\rm iso}$&$\langle|\mathbf D|\rangle$&$\langle\|\Gamma\|_F\rangle$&Mismatch\\\colrule
3.934&$-$15.6904&0.2706&0.0298&0.0258\\
5.543&$-$0.3062&0.0527&0.0154&0.0010\\
5.586&0.4623&0.0172&0.0054&0.0023\\
6.797&0.0535&0.0508&0.0047&0.0004\\
6.867&0.3742&0.0039&0.0001&0.0000\\
\end{tabular}\end{ruledtabular}
\end{table}

The largest DMI occurs for the NN shell (Table~\ref{tab:rel}). Its mean magnitude is 0.271 meV. For the bond approximately along $+x$, we obtain
\begin{equation}
\J^M_{12}=\begin{pmatrix}
-15.7086&0.0513&0.1136\\
-0.0410&-15.6704&-0.2349\\
-0.1105&0.2490&-15.6920
\end{pmatrix}\,\mathrm{meV}.\label{tensor}
\end{equation}

The antisymmetric part gives $\mathbf D=(-0.2420,-0.1121,0.0462)$ meV. The corresponding signs of $D_z$ agree with the merged TB2J results for all six NN bonds, but the reduction differs between bonds. For the $+x$ and $-x$ bonds the inverse response gives 0.0462 and $-0.1121$ meV, compared with 0.1890 and $-0.6504$ meV from TB2J. Differences between the input Hamiltonians may also contribute to this comparison. The relatively large DMI at 6.797 \AA\ shows that it need not be negligible on a shell with weak isotropic exchange.

For a common relativistic Hamiltonian and the N\'eel vector along $\mathbf u=[11\bar2]/\sqrt6$, the mean transverse NN exchange is $-38.841$ meV from PT and $-15.688$ meV from $1/X$. The mean absolute DMI projection decreases from 0.2048 to 0.1215 meV. For the first NNN shell the same quantity increases from 0.0263 to 0.0339 meV. Thus the correction to the DMI depends on the bond as well as on the method.

We also test the SRA using the full transverse matrix products before separating the isotropic and anisotropic terms. For the NN shell it gives $J^{\rm iso}=-15.6916$ meV, $\langle|\mathbf D|\rangle=0.27074$ meV and $\langle\|\Gamma\|_F\rangle=0.02985$ meV, compared with $-15.6904$, 0.27064 and 0.02984 meV from direct inversion. The small intersite susceptibility explains the agreement of the two inverse-response calculations, which use the same approximate relativistic kernel. The two reference orientations that determine each diagonal tensor component give differences of order 0.026 meV, comparable to the symmetric anisotropy itself. The present results therefore do not establish a configuration-independent symmetric exchange tensor or a separate Kitaev interaction.
\begin{table}[t]
\caption{Dependence of the $\Gamma$ intersublattice transverse interaction on the bare spin constraints ($6^3$ electronic mesh, reference along $z$). These are sums over lattice translations, not NN bond parameters. All values in meV.}\label{tab:lig}
\begin{ruledtabular}\begin{tabular}{lrr}
Constraint&$J_{12}(\Gamma)$&$D^z_{12}(\Gamma)$\\\colrule
Fe transverse only&$-$93.487&$-$0.477\\
Fixed Fe longitudinal&$-$93.487&$-$0.477\\
Fixed Bi&$-$93.923&$-$0.472\\
Fixed O&$-$103.010&$-$0.572\\
Fixed O and Bi&$-$114.694&$-$0.660\\
All other spin components fixed&$-$114.694&$-$0.667\\
\end{tabular}\end{ruledtabular}
\end{table}

Table~\ref{tab:lig} separates the effects of constraining O, Bi and longitudinal Fe moments. Fixing the O moments increases the magnitude of the intersublattice DMI at $\Gamma$ by 20\%; fixing the Fe longitudinal components has almost no effect. Fixing both O and Bi increases it by 38\%. The intersublattice sums quantify the effect of the bare spin constraints; the interacting ligand-screened DMI requires the ligand interaction kernel. The frequency-even DMI of the insulator is nearly constant below 100 meV (0.133415 to 0.133531 meV for the mean NN $|D_z|$).
\subsection{Long-wavelength chiral interaction and cycloid}
The spatially odd part of the DMI produces a term linear in the gradient of the N\'eel vector, while the spatially even combination can couple staggered and uniform magnetization. We take the propagation direction $\mathbf t=[1\bar10]/\sqrt2$ and polar axis $\mathbf p=[111]/\sqrt3$, with the N\'eel vector along $\mathbf u=\mathbf p\times\mathbf t=[11\bar2]/\sqrt6$. To avoid truncating the sum of real-space interactions, we calculate the susceptibility at small physical $q$ along $\mathbf t$ by diagonalizing the Hamiltonian at $\kvec\pm\q/2$.

Let $R=(m_1 1_2,\,m_2 1_2)^T$ be the $4\times2$ matrix formed from the two signed axial moments of Fe$_1$ and Fe$_2$. For a unit staggered transverse displacement the $2\times2$ angular energy derivative per Fe in the $(\mathbf p,\mathbf t)$ plane is $Q_N^M=R^TK_TR/2$. The corresponding field response uses the common transverse field angles and the response to the field rotations. For a circular modulation the changes in harmonic energy per Fe are written
\begin{equation}
\Delta E(q)=\frac12 A q^2-\D q,\label{continuum}
\end{equation}
with
\begin{align}
A(q)&=\frac{\Tr[Q_N(q)-Q_N(0)]}{2q^2},\\
\D(q)&=-\frac{\operatorname{Im}Q_N^{12}(q)}{2q}.\label{grad}
\end{align}
The transverse axes $(\mathbf p,\mathbf t)$ fix the sign of $\D$. The local interaction and diagonal angular term cancel in these differences. Since the Fe positions have equal projections along $\mathbf t$, no relative basis-site phase is needed. The coefficients are defined by the limit $q\to0$.

The stiffness $A$ sets the energy cost of a slow rotation of the N\'eel vector, while $\D$ selects its handedness. Without SOC the $4^3$ calculation gives $A^M=259.44$ and $A^B=601.24$ meV \AA$^2$. On the $8^3$ mesh at $q=0.02$~\AA$^{-1}$ (Table~\ref{tab:grad}), with SOC the inverse response gives $A=252.49$ meV \AA$^2$ and $\D=0.8981$ meV \AA; field rotations give 593.18 meV \AA$^2$ and 1.0396 meV \AA. The inverse response reduces the stiffness to 43\% but the chiral term only to 86\% of the field values. The latter is a signed sum of the DMI contributions, so changes of individual bond magnitudes need not give the same change of the chiral coefficient. Scaling SOC by $\lambda$ in the insulator gives $\D^M\simeq0.826\lambda$ meV \AA\ on the $4^3$ mesh, with less than 0.4\% change of $A$. The chiral energy is approximately first order in SOC.

Neglecting anisotropy and uniform canting relaxation, the energy of a circular cycloid has a minimum at $q_0=\D/A$. The two calculations give periods $2\pi/|q_0|$ of 176.6 and 358.5 nm for the moment and field response, respectively. The observed period is 62--64 nm \cite{jeong12,matsuda}. At our inverse-response stiffness, reproducing the observed period would require $\D=2.48$--2.56 meV \AA, nearly three times the calculated value. A planar continuum model that includes the calculated anisotropy does not stabilize the cycloid for any of the calculated sets of $A$ and $\D$ (Appendix~\ref{app:rel}). The calculated coefficients refer to small rotations about the normal to the cycloid plane; applying them to a full rotation of the N\'eel vector is an additional approximation. The measured DMI coefficients refer to particular effective chiral bonds rather than individual NN vectors. The conversion and the role of anisotropy are discussed in Appendix~\ref{app:rel}.
\subsection{Magnetic anisotropy and zone-center modes}
The spin-wave gap depends on the diagonal rotational restoring energy and the frequency dependence of the response as well as the off-site exchange tensor. We calculate the two low-energy modes at $\q=0$ for homogeneous antiferromagnetic configurations with SOC, allowing relative rotations of the two sublattice exchange fields. The calculation uses the undoped Hamiltonian at zero electronic temperature with 98 occupied spinor bands per $\kvec$ point.

The exchange-field calculation uses two groups of orbitals, each containing a Fe site and the ligand orbitals assigned to that sublattice. The dynamical response to rotation of these fields is
\begin{equation}
\mathcal K^B(z)=C-\Pi(z),\label{gapB}
\end{equation}
where $C$ is the diagonal angular derivative in Eq.~(\ref{pt}). The moment response is obtained from Eq.~(\ref{kernel}) with the nonrelativistic $I$. The two zone-center frequencies follow from the low-energy roots of the two angular responses. Both the linear and quadratic terms in frequency are retained (Appendix~\ref{app:rel}).

We compare homogeneous antiferromagnetic configurations with the N\'eel vector along the polar [111] axis and two in-plane directions ($\mathbf t=[1\bar10]/\sqrt2$ and $\mathbf u=[11\bar2]/\sqrt6$). The field torques induce a small homogeneous canting. After relaxing the relative orientation of the two field groups, the relative field angle is $0.314^\circ$ and the net Fe spin moment is $0.0115\,\mub$ per Fe. The polar state lies 0.02275 meV/Fe above the canted in-plane state, so the calculation at fixed field magnitude favors an easy plane. This difference includes intersite anisotropy and the energy gained by canting; it is not an isolated single-ion anisotropy \cite{weingart12}.
\begin{table*}[t]
\caption{Low-energy zone-center roots $z=\hbar\omega$ (meV) from Eqs.~(\ref{gapdetB}) and (\ref{gapM}) at zero electronic temperature. The in-plane entries use $\mathbf t=[1\bar10]/\sqrt2$. Positive imaginary roots denote unstable directions of the homogeneous field-rotation model. The SOC-off zeros follow from rotational symmetry. The very small in-plane mode is not numerically resolved. The last two columns are numerical roots of the projected moment kernel with the nonrelativistic interaction $I$, not physical relativistic gap predictions.}\label{tab:gap}
\begin{ruledtabular}\begin{tabular}{lrrrr}
Reference&$z_1^B$ ($4^3$), $z_2^B$ ($4^3$)&$z_1^B$ ($6^3$), $z_2^B$ ($6^3$)&$z_1^M$ ($4^3$), $z_2^M$ ($4^3$)&$z_1^M$ ($6^3$), $z_2^M$ ($6^3$)\\\colrule
SOC off & $0,\ 0$ & $0,\ 0$ & $0,\ 0$ & $0,\ 0$\\
Polar, collinear & $1.997i,\ 1.997i$ & $2.115i,\ 2.115i$ & $13.833,\ 13.833$ & $13.818,\ 13.818$\\
In-plane, collinear & $0.009,\ 1.904$ & $0.010,\ 2.029$ & $14.074,\ 14.108$ & $14.076,\ 14.118$\\
In-plane, canted & $0.011,\ 2.010$ & $0.012,\ 2.126$ & $14.086,\ 14.125$ & $14.087,\ 14.135$\\
\end{tabular}\end{ruledtabular}
\end{table*}

In the homogeneous canted state the field-rotation response gives an out-of-plane excitation of 2.13 meV. The other polarization, in the easy plane, has a much smaller energy (about 0.012 meV) that is not resolved reliably. The collinear polar configuration is unstable in the same model. Without SOC both modes vanish. The zone-center modes test only stability against homogeneous rotations.

The projected inverse moment response, in contrast, gives two modes near 14 meV. The two small angular restoring energies of the field-rotation calculation are approximately zero and 0.04575 meV; those of the projected inverse response are 3.870 and 3.893 meV. The projected response thus assigns too large a restoring energy to homogeneous moment rotations. The local interaction was determined without SOC, and the geometric term in Eq.~(\ref{rot}) is unknown for the nonstationary constrained-moment reference. We cannot assign the discrepancy to either term alone. Enforcing a zero mode in the relativistic response would also remove physical anisotropy.

The measured low-energy modes near 1.1 and 2.5 meV belong to the cycloid \cite{matsuda,jeong14}. The 2.13 meV homogeneous mode is of the same energy scale but cannot be identified with either measured mode. Neutron fits favor a weak polar easy-axis single-ion coefficient, whereas our calculated total band-energy difference favors an easy plane. The two quantities describe different parts of the angular energy. The field-induced transition from the cycloid to homogeneous canting near 18.8 T \cite{nagel} also constrains the anisotropy and the coupling to uniform magnetization.
\section{Carrier doping}\label{sec:carriers}
\subsection{Band filling at fixed exchange field}
We define $x$ as the number of added electrons per Fe, with $x<0$ for hole doping. In this subsection the exchange field and lattice of the reference Hamiltonian are held fixed and the chemical potential is set by $98+2x$ electrons in the primitive cell. The electronic temperature is 300 K. Without SOC the valence and conduction band edges are 1.331 eV below and 0.848 eV above the reference chemical potential; a shift within the gap does not change the occupation at zero temperature.
\begin{figure*}[t]
\includegraphics[width=0.96\textwidth]{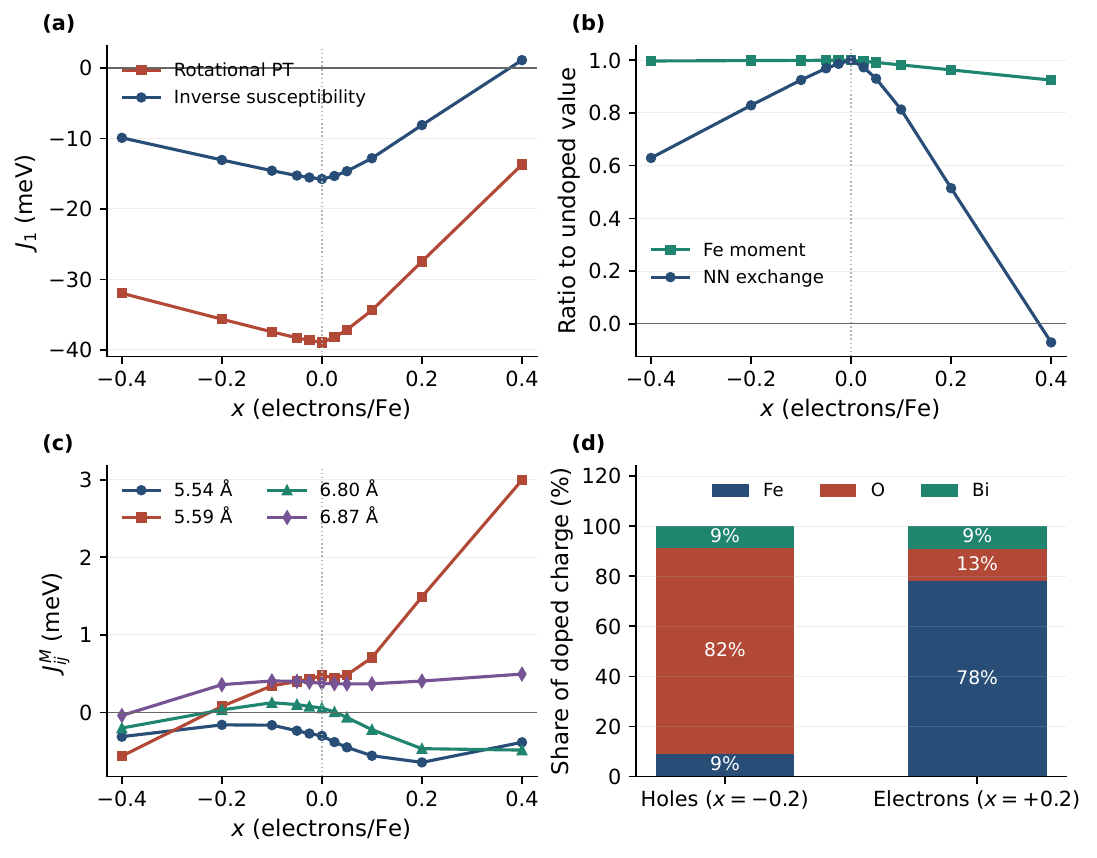}
\caption{Exchange and local moments versus carrier concentration $x$ (electrons per Fe) at fixed exchange field, without SOC. (a) NN exchange from PT and inverse susceptibility. (b) The signed ratio $J_1^M(x)/J_1^M(0)$ and the normalized Fe moment $M(x)/M(0)$. A negative exchange ratio denotes a reversal of the NN interaction. (c) Further-neighbor inverse-response exchange. (d) Fractions of the added or removed charge on Fe, O and Bi at equal electron and hole concentrations. All exchange values count each bond once. The inverse response uses the site-local interaction. Results are for the reference Hamiltonian at 300 K on the $6^3$ mesh; lines connect calculated points.}\label{fig:doping}
\end{figure*}

Both electron and hole doping weaken the NN antiferromagnetic exchange [Fig.~\ref{fig:doping}(a)]. At $x=0.2$, the magnitude of $J_1^M$ decreases by about one half and that of $J_1^B$ by about 30\%. At $x=0.4$ the site-local NN interaction changes sign while the Fe moment remains $3.83\,\mub$. The further-neighbor interactions do not follow the same concentration dependence [Fig.~\ref{fig:doping}(c)]: the ferromagnetic face-diagonal interaction increases from 0.48 to 2.99 meV between $x=0$ and 0.4.

The electron--hole asymmetry is related to the orbital character of the carriers [Fig.~\ref{fig:doping}(d)]. At $x=+0.2$, approximately 78\% of the added charge is on Fe and 13\% on oxygen. At $x=-0.2$, approximately 82\% of the removed charge comes from oxygen and only 9\% from Fe. Added electrons occupy minority-spin Fe states and reduce the Fe moment. Holes change mainly the ligand occupation, with little change in the Fe moment.

With the site-local interaction the lowest eigenvalue of $K_T(\q,0)$ first becomes negative at a sampled nonzero wavevector between $x=0.325$ and 0.350, whereas the field-rotation response remains stable. As shown next, this instability is a consequence of the fixed exchange field. Appendix~\ref{app:dope} gives the full exchange values.

\subsection{Self-consistent doped states}\label{sec:scdope}
\begin{figure*}[t]
\includegraphics[width=\textwidth]{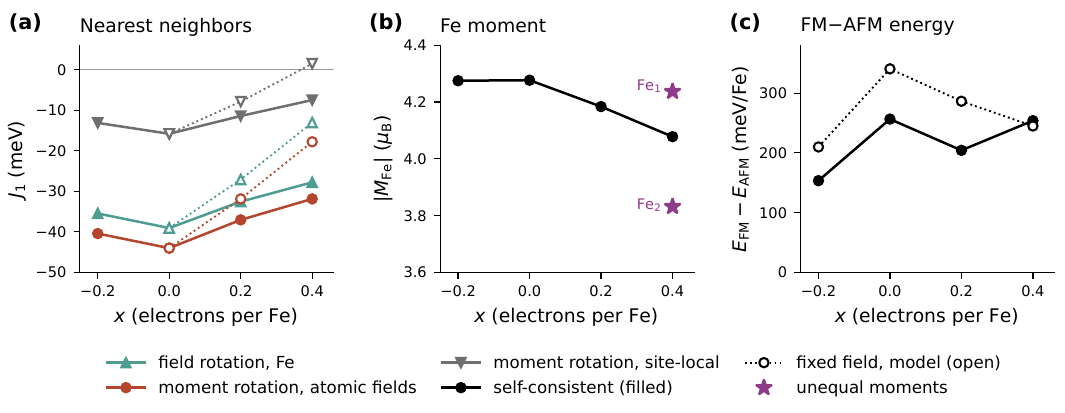}
\caption{Self-consistent carrier doping at $U=4$ eV. (a) NN exchange from the self-consistent states with equal Fe moments (filled) and from filling the bands of the undoped Hamiltonian (open). (b) Fe moment (Mulliken); stars are the two Fe sites of the lower-energy state at $x=0.4$. (c) FM--AFM energy difference from self-consistent total energies (filled) and from the separable model of Appendix~\ref{app:sep} at 20 K (open), for equal amplitudes of the two sublattices. The definitions of exchange are named as in Fig.~\ref{fig:U}.}\label{fig:scdope}
\end{figure*}
\begin{table*}[t]
\caption{Self-consistent doped states at $U=4$ eV { ($6^3$ electronic mesh)}. Fe moments (Mulliken, $\mub$), fractions of the added charge on Fe, O and Bi, FM--AFM energy difference (meV per Fe), NN exchange (meV), and the relative-rotation (optical) energy at $\Gamma$ and the lowest restoring energy at the nonzero wavevectors of the $2^3$ and $3^3$ $\q$-meshes (meV, second derivatives with respect to the Fe angles). The last two rows are obtained by filling the bands of the undoped Hamiltonian; their moments are L\"owdin values.}\label{tab:scdope}
\begin{ruledtabular}\begin{tabular}{lrrrrrrrrrrrrr}
&&\multicolumn{3}{c}{Charge fraction}&&\multicolumn{4}{c}{$J_1$}&\multicolumn{2}{c}{$\JMa$}&\multicolumn{2}{c}{$J^M$}\\
State&$M_{\rm Fe}$&Fe&O&Bi&$E_{\rm FM}-E_{\rm AFM}$&$J^B$&$\JBa$&$\JMa$&$J^M$&$\Gamma$&min.&$\Gamma$&min.\\\colrule
$x=-0.2$&$\pm4.275$&0.15&0.47&0.38&153.4&$-35.49$&$-40.45$&$-40.45$&$-13.14$&456.3&101.7&138.5&28.2\\
$x=0$&$\pm4.277$&--&--&--&256.5&$-39.08$&$-43.93$&$-44.04$&$-15.82$&531.7&126.3&188.3&48.0\\
$x=0.2$&$\pm4.184$&0.25&0.29&0.46&204.2&$-32.58$&$-37.10$&$-37.07$&$-11.43$&444.2&105.0&133.7&31.5\\
$x=0.4$, equal&$\pm4.078$&0.26&0.28&0.46&253.9&$-27.80$&$-32.00$&$-31.89$&$-7.49$&387.9&89.2&94.6&19.9\\
$x=0.4$, unequal&$4.237$, $-3.832$&0.28&0.26&0.46&295.2&$-30.02$&$-34.06$&$-34.00$&$-8.69$&408.7&93.5&102.4&20.1\\\colrule
$x=0.2$, rigid bands&$\pm3.986$&--&--&--&--&$-27.11$&$-32.00$&$-31.89$&$-7.89$&378.8&90.6&91.7&20.4\\
$x=0.4$, rigid bands&$\pm3.826$&--&--&--&--&$-13.06$&$-18.00$&$-17.80$&$1.48$&201.1&50.3&$-25.2$&$-15.2$\\
\end{tabular}\end{ruledtabular}
\end{table*}

When the charge and spin densities relax, the exchange still weakens for both signs of doping, but the effect of added electrons is about one half of that found at fixed field (Fig.~\ref{fig:scdope} and Table~\ref{tab:scdope}). At $x=0.2$ and 0.4, $\JMa_1$ is reduced in magnitude by 16\% and 28\% and $J_1^M$ by 28\% and 53\%. Holes at $x=-0.2$ reduce them by 8\% and 17\%, and the site-local value then equals the rigid-band result. The exchange remains antiferromagnetic in all definitions at $x=0.4$, where rigid bands give a ferromagnetic $J_1^M$. The restoring energies for transverse rotations are positive at all sampled wavevectors for every definition of the interaction. For the same wavevectors at $x=0.4$ rigid bands give a lowest site-local energy of $-15$ meV at nonzero $\q$ and $-25$ meV for relative rotation at $\Gamma$. The rigid-band transverse instability is thus removed by self-consistency. These meshes do not include wavevectors close to $\Gamma$, and stability at all wavevectors is not demonstrated.

The Fe moment changes little under hole doping ($-0.002\,\mub$), while the oxygen moment decreases from 0.053 to $0.036\,\mub$. Electrons reduce the Fe moment by 0.09 and $0.20\,\mub$ at $x=0.2$ and 0.4. This asymmetry agrees with the rigid-band picture. The total charge is redistributed much more evenly: only about one quarter of the added electron charge resides on Fe in the Mulliken analysis, because the other electrons screen the carriers in the minority-spin Fe states. Mulliken fractions depend on the basis and are given only for this comparison { among self-consistent states}.

The FM--AFM energy difference decreases by 40\% for holes and 20\% for electrons at $|x|=0.2$. The AFM state thus becomes less stable relative to the FM state without a comparable change of the Fe moment. At $x=0.4$ the difference returns to nearly the undoped value although the small-angle exchange continues to decrease, which shows that the two are no longer described by one Heisenberg model in the metal. All these states are homogeneous; energies of localized carriers with lattice relaxation \cite{he16} are not included.
\subsection{Unequal Fe moments and longitudinal response}\label{sec:unequal}
At $x=0.4$ the calculation has two self-consistent solutions. Starting from equal moments, the two Fe sites remain equivalent with $\pm4.078\,\mub$. Starting from unequal moments of 5 and $-3.5\,\mub$, the calculation converges to moments of 4.237 and $-3.832\,\mub$, which is lower by 41 meV per Fe in total energy and by 36 meV in the electronic free energy at 300 K. The total moment is $0.8\,\mub$ per cell, equal to the number of added electrons, and one spin channel retains a gap. The added electrons thus occupy a single spin channel, and the Fe site with the smaller moment has 0.08 more electrons. At $x=0.2$ the same unequal starting moments return to equal moments. The transition to a ferrimagnetic state therefore occurs between $x=0.2$ and 0.4 in the ten-atom cell with fixed lattice. We did not start the hole-doped calculation from unequal moments. Whether the equal-moment solution at $x=0.4$ is a local minimum or is retained by symmetry was not determined.

\begin{figure*}[t]
\includegraphics[width=0.96\textwidth]{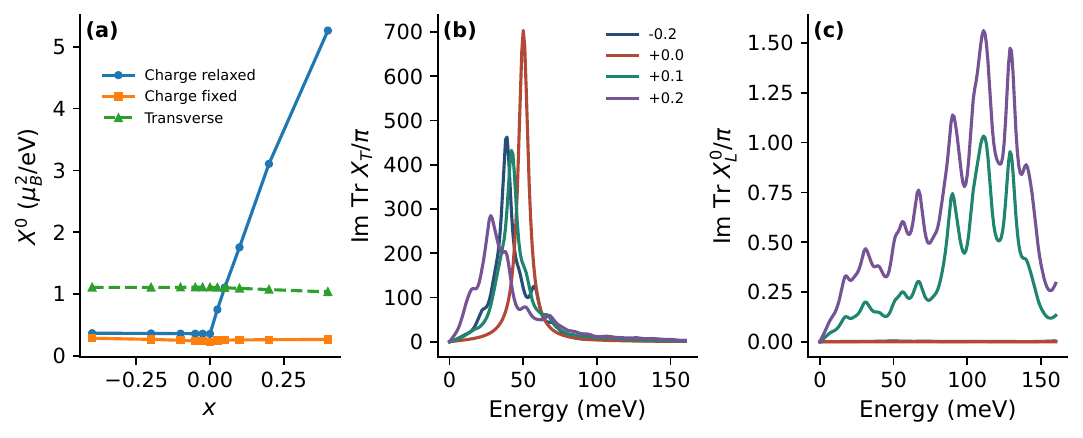}
\caption{Doping dependence of the nonrelativistic response at fixed exchange field ($6^3$). (a) Largest bare susceptibility eigenvalues at $\Gamma$, with relaxed and fixed Fe charge for the longitudinal response. (b) Transverse collective spectra in the local sum-rule model and (c) bare longitudinal spectra, both at $(1/2,0,0)$ in rhombohedral reciprocal units. Legend in (b) gives electrons per Fe and applies to (c). Spectral units are $\mub^2$/eV; broadening is 4 meV.}\label{fig:charge}
\end{figure*}

The origin of this instability can be seen in the longitudinal response of the reference Hamiltonian. A field along the local Fe moment can change both its spin polarization and its charge. In the insulator the bare longitudinal Fe susceptibility at $\Gamma$ is
\begin{equation}
X^0_L=\begin{pmatrix}0.32764&-0.02667\\-0.02667&0.32765\end{pmatrix}\ \mub^2/\mathrm{eV}.
\end{equation}
Its largest eigenvalue is 0.3543 $\mub^2$/eV, much smaller than the transverse value 1.1084. Holding the projected Fe charge fixed gives
\begin{equation}
X^{0,c}_{LL}=X^0_{LL}-X^0_{Ln}(X^0_{nn})^{-1}X^0_{nL},\label{charge}
\end{equation}
where $n$ denotes the local charge. This constraint fixes the projected charge without including a charge-screening kernel. The largest eigenvalue of the bare longitudinal response increases from 0.354 to $5.262\,\mub^2$/eV at $x=0.4$. At fixed local Fe charge it changes only from 0.228 to $0.264\,\mub^2$/eV [Fig.~\ref{fig:charge}(a)]. Most of the additional response is associated with fluctuations of the Fe charge. Without SOC the collinear transverse and longitudinal components do not mix, $X_{TL}=0$.

The separable model of Appendix~\ref{app:sep} gives the corresponding energies. When the charges of the two Fe--ligand groups respond freely, the energy decreases for unequal exchange fields of the two sublattices already at small electron doping. When the group charges are fixed, the curvature at $x=0.2$ is close to zero and at $x=0.4$ it is negative, but its magnitude is about 1\% of that with free charges. The self-consistent calculation, which contains the full Hartree and exchange-correlation response, gives equal moments at $x=0.2$ and unequal moments at $x=0.4$. It is therefore close to the limit of strong charge screening, and the large instability with free charges is not physical.
\subsection{Spin excitations in the doped states}

The dynamical response of the doped states is calculated at fixed exchange field. Electron doping introduces low-energy intraband excitations. At $(1/2,0,0)$ the transverse peak moves from 50 meV at $x=0$ to 28 meV at $x=0.2$ in the projected nonrelativistic response. The longitudinal electron--hole spectrum acquires substantial low-energy weight [Fig.~\ref{fig:charge}(b,c)]. At $x=0.2$, the integrated bare weight below 160 meV is $0.1055\,\mub^2$ in the longitudinal channel and $1.73\times10^{-4}\,\mub^2$ in the transverse channel. Spin-conserving transitions in partially occupied bands supply most of this weight; a transverse magnon linewidth cannot be inferred from the longitudinal spectrum. The intraband terms must be calculated explicitly because the small-frequency and small-wavevector limits need not agree in a metal.
\subsection{Carrier dependence of relativistic exchange}
\begin{figure*}[t]
\includegraphics[width=0.96\textwidth]{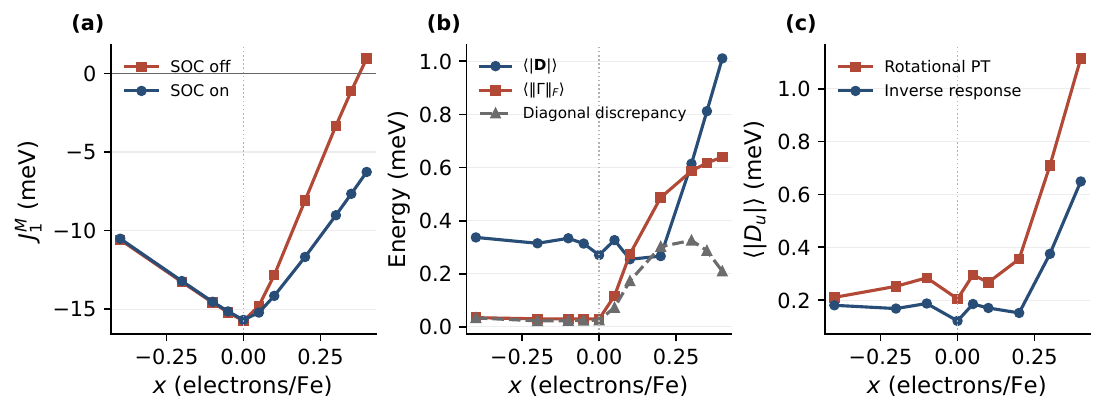}
\caption{Relativistic exchange versus carrier concentration at 300 K and fixed exchange field. (a) SOC-on reconstructed NN isotropic exchange and the SOC-off transverse exchange on the same $4^3$ mesh. (b) Mean magnitude of the NN DMI and norm of the symmetric exchange from the reconstructed tensor; the discrepancy between redundant diagonal components is also shown. (c) Mean absolute NN DMI projection along $\mathbf u$ from inverse susceptibility and field rotations using the same Hamiltonian. The metallic values depend on the electronic mesh; the diagonal-component discrepancy is a test of transferability, not an error bar.}\label{fig:dopingrel}
\end{figure*}
For the reference Hamiltonian at fixed exchange field with SOC, the transverse NN exchange remains antiferromagnetic at $x=0.4$ ($-6.26$ meV), while the reconstructed mean DMI and symmetric anisotropy increase to 1.01 and 0.64 meV, respectively [Fig.~\ref{fig:dopingrel}(b)]. Figure~\ref{fig:dopingrel}(a) compares exchange with and without SOC on the same mesh. Both exchange methods give a larger ratio of DMI to isotropic exchange at high electron concentration [Fig.~\ref{fig:dopingrel}(c)]. The magnitudes of the metallic DMI and symmetric anisotropy remain sensitive to electronic integration and the reference orientation.

SOC changes the occupations of conduction states as well as the magnetic matrix elements. At fixed $x=0.1$ the chemical potential changes by about 70 meV upon introducing SOC in the coarse-mesh calculation. A perturbation expansion in SOC at fixed nonrelativistic occupations is therefore questionable near the conduction-band edge. The small-wavevector chiral interaction is especially sensitive to the states near the Fermi surface. Neither a change of cycloid handedness nor its period is established by these calculations. The low-temperature and contour calculations retain the trend of weaker NN antiferromagnetic exchange, but the metallic chiral coefficient remains unconverged (Appendix~\ref{app:dope}).
\section{Discussion}
\subsection{Form of the magnetic interaction}
Previous neutron and first-principles studies established the dominant antiferromagnetic Fe--Fe exchange, the chiral interactions and the cycloidal order of \bfo\ \cite{jeong12,matsuda,xu,xu19,xu21}. The present calculations address the relation between exchange obtained from different magnetic perturbations. The SRA reproduces the dominant site-local inverse exchange, so higher orders of the intersite susceptibility do not explain its difference from PT. The difference is due to the assumed interaction. With atomic fields that rotate rigidly, moment rotations and rotations of all fields give nearly the same energies. Agreement between two responses of this kind does not show, however, that the exchange field of the self-consistent calculation rotates rigidly.

The total energies provide this information. For LSDA and PBE they favor the interaction in which the field follows the moment of the site. Field rotations then overestimate the stiffness by about one third in LSDA. The exchange obtained from the inverse susceptibility with a site-local kernel \cite{antropov} is in this case the better description of small moment rotations, even in an insulator with large moments. For PBE+$U$ the collinear energies favor rigid rotation. An orbital-dependent potential built from the occupation matrix of the $3d$ shell introduces a part of the field that is not a function of the local magnetization, and its share grows with $U$. The discrepancy between the two definitions also grows with $U$. A quantitative theory requires an inverse response in which the semilocal and Hubbard contributions enter with different kernels, and its results have to be compared with noncollinear PBE+$U$ energies.

The spin-wave spectrum does not resolve this question at present, since the measured bandwidth lies between the two limits. The agreement of static responses also does not determine their frequency dependence. The mixed susceptibility and effective interaction have to be calculated at finite frequency for a dynamical test in the rigid-field description.

\subsection{Carrier-dependent magnetic order}
The magnitude of the Fe moment and the stability of the antiferromagnetic order respond differently to doping. Electrons enter predominantly minority-spin Fe states, and holes mainly change the ligand occupation. Both reduce the exchange and the FM--AFM energy difference while the moments remain close to $4\,\mub$. Rigid bands overestimate the effect of electrons. In particular, the change of sign of the site-local NN exchange and the resulting transverse instability are absent when the density relaxes. The self-consistent instability at high electron doping is longitudinal: the sublattices acquire different moments and a net magnetization, with a small charge transfer between the Fe sites. This differs from canting, for which the magnitudes of the moments stay equal.

A net moment of $0.4\,\mub$ per Fe would be directly observable, but the homogeneous state considered here competes with localized carriers. Electrons in \bfo\ were found to localize on Fe sites with a local lattice expansion \cite{he16}. A state in which one sublattice carries the added electrons can be regarded as a uniform analog of such localization, and larger cells with lattice relaxation are needed to establish which state is stable. Ca- and Pb-substituted oxygen-deficient samples can show enhanced magnetic coupling and cycloid suppression \cite{chou}; substitution and strain can also change the period \cite{cofilm}. Such observations involve chemical and structural changes that are absent from the present calculations.

\subsection{Chiral exchange and excitation gaps}
In the insulator the nonzero DMI arises principally to first order in SOC. The small oxygen spin moment does not imply an insignificant contribution to the DMI, as shown by changing the oxygen spin constraints. This is consistent with the role of Fe--O hybridization in the neutron form factor and with the dependence of the interactions on polar and octahedral distortions \cite{xu,xu19,xu21}. The computed ligand effect is a bare response test.

The relativistic calculations use the site-local interaction and field rotations of the PBE+$U$ reference Hamiltonian. The stiffness, and with it the cycloid period, therefore carries the uncertainty discussed above. The inverse response reduces $A$ more strongly than $\D$, but the circular pitch remains too large, and with the calculated easy-plane anisotropy a planar cycloid is not stabilized for any of the three calculated sets of coefficients (Appendix~\ref{app:rel}). The low-energy spectrum requires a stationary cycloid, its anisotropy and its dynamical susceptibility. The metallic coefficients change between meshes, and no reversal of handedness or doped cycloid period can be inferred.
\section{Conclusions}
The exchange of insulating \bfo\ derived from the inverse susceptibility depends on the form of the magnetic interaction. If the exchange fields of all atoms rotate rigidly, moment and field rotations give the same nearest-neighbor exchange within 1\% at $U=4$ eV. A site-local interaction gives an exchange smaller by a factor of 2.8. Self-consistent spin spirals support the site-local interaction in LSDA and PBE, where field rotations overestimate the stiffness by at least one third. With $U=3$--5 eV the FM--AFM energy difference agrees with the rigid-field results within about 12\% and exceeds the site-local result by factors of 2.4--3.3. The interaction appropriate for small rotations in PBE+$U$ remains to be determined from noncollinear calculations with the Hubbard term.

Electron and hole doping weaken the antiferromagnetic exchange, while the Fe moments remain large. Self-consistency reduces the effect of electron doping by about one half relative to rigid bands and removes the transverse instability at the sampled wavevectors. At $x=0.4$ a ferrimagnetic state with unequal Fe moments and a moment of $0.8\,\mub$ per cell is lower in energy than the antiferromagnet with equal moments. The longitudinal response is dominated by charge transfer between the sublattices, which screening strongly suppresses.

In the insulator the static susceptibility and the chiral coefficient of the site-local response are converged. The chiral response of the doped metal is not. The dynamical response in the rigid-field description, carrier localization with lattice relaxation, and the energy and excitations of the relativistic cycloid remain to be calculated.

\begin{acknowledgments}
This work at Ames National Laboratory was supported by the U.S. Department of Energy, Office of Science, Basic Energy Sciences, Materials Sciences and Engineering Division. Ames National Laboratory is operated for the U.S. Department of Energy by Iowa State University under Contract No.~DE-AC02-07CH11358.
\end{acknowledgments}

\appendix
\section{Static susceptibility at zero electronic temperature}\label{app:contour}
We integrate along the upper half of an ellipse from $E_l$ to $\mu$,
\begin{align}
 \zeta(t)&=c-a\cos t+ib\sin t,\quad 0\leq t\leq\pi,\\
 c&=(\mu+E_l)/2,\quad a=(\mu-E_l)/2,\quad b=0.4a.
\end{align}
Here $E_l$ is 8 eV below the bottom of the sampled spectrum. The Gauss--Legendre weights include $d\zeta/dt$. If $Q(\q)=\int_{C_+}d\zeta\,F(\q,\zeta)$ denotes the matrix integral along the upper path, then $X^0=(Q-Q^\dagger)/(2\pi i)$. Using the adjoint retains the antisymmetric spin components of the relativistic response at finite $\q$. A discrete Fourier transform of the projected Green functions and their real-space products yields $F$ on the full magnetic reciprocal mesh. We invert the response after integration over energy and electronic wavevectors.

Table~\ref{tab:contourbench} shows the convergence of the $6\times6$ Fe spin response for the insulating reference with N\'eel vector along $[11\bar{2}]/\sqrt{6}$. With 64 quadrature points the maximum difference from the spectral sum, over all 64 magnetic wavevectors and matrix elements, is about $10^{-9}\,\mub^2$/eV. The NN mean transverse exchange and the projected DMI magnitude also agree with the spectral calculation.

\begin{table}[t]
\caption{Zero-temperature insulating contour benchmark on $4^3$ electronic and magnetic meshes. $N_c$ is the number of Gauss--Legendre points on the upper ellipse; $\Delta X^0$ is the maximum absolute difference from the spectral result ($\mub^2$/eV). The NN exchange and mean absolute DMI projection along the reference N\'eel vector are in meV, once per bond.}\label{tab:contourbench}
\begin{ruledtabular}\begin{tabular}{rrrr}
$N_c$&$\Delta X^0$&$J_1^M$&$\langle |D_{1u}^M|\rangle$\\\colrule
16&$1.87\times10^{-2}$&$-15.729558$&0.121547\\
32&$1.14\times10^{-4}$&$-15.688313$&0.121477\\
64&$1.15\times10^{-9}$&$-15.687726$&0.121474\\
128&$2.56\times10^{-13}$&$-15.687726$&0.121474\\
\end{tabular}\end{ruledtabular}
\end{table}

For a partially occupied band, the contour endpoint must resolve states near $\mu$. We distinguish electronic temperature $T_e$ from an imaginary endpoint displacement $\eta_c$. An endpoint at $\mu+i\eta_c$ gives the occupation
\begin{equation}
 f_{\eta_c}(\epsilon)=\frac12+\frac{1}{\pi}\arctan\frac{\mu-\epsilon}{\eta_c}.
\end{equation}
Its algebraic tails modify occupations far from $\mu$. In the metallic calculations we subtract the leading tails by integrating at two endpoints with the same chemical potential:
\begin{align}
 \widetilde X^0_{\eta_c}&=2X^0_{\eta_c}-X^0_{2\eta_c},\\
 \widetilde f_{\eta_c}&=2f_{\eta_c}-f_{2\eta_c}.\label{regocc}
\end{align}
The leading $\eta_c/|\mu-\epsilon|$ occupation error cancels. The resulting occupation is monotonic; its deviation from the zero-temperature step decays as $|\epsilon-\mu|^{-3}$ away from the endpoint. We integrate along the upper path ending at $\mu+i\eta_c$ and subtract the integral from $\mu+i\eta_c$ to $\mu+2i\eta_c$. The upper path is divided into five intervals with finer subdivisions near $\mu$; we use 64 Gauss points in the first interval and 16 in each remaining interval, and 16 on the endpoint segment. The chemical potential is obtained from $\widetilde f_{\eta_c}$ at fixed total occupation, and the moments are evaluated with the same occupations and eigenstates. There is no Fermi--Dirac smearing, but $\eta_c$ still broadens the occupation step. The dynamical contour method requires additional energy integrals \cite{lounis}; here we use Eq.~\eqref{bubble} for the dynamical response.

\section{Spin-wave normalization and additional results}\label{app:dyn}
For a spin Hamiltonian with positive antiferromagnetic $j_n$, spin length $s$ and pair multiplicity $c$, the linear spin-wave frequencies scale as $csj_n$. To compare the fits using Eq.~(\ref{pair}) with $S_0=5/2$, one must set $J_n^{\rm eq}=-cS_0 s j_n$. The corresponding static classical energy would instead have $J_n^{\rm cl}=-cs^2j_n$ if $s$ were also used as the static length. These two conversions differ when $s\ne S_0$. The frequency fit therefore does not independently determine the static exchange energy.

Table~\ref{tab:exp} gives the frequency-equivalent constants. We reconstruct each fitted dispersion at the same 64 wavevectors used in the electronic calculations. The experimental NN constants in this convention lie between $-24$ and $-33$ meV. The static field-rotation value $-38.94$ meV exceeds them in magnitude, whereas the static value $-15.76$ meV for the site-local interaction is smaller. The static exchange constants alone do not determine the pole energies because the dynamical coefficients also differ. The substantial antiferromagnetic body-diagonal term in the fit of Xu et al. is not reproduced by the weak calculated interactions at 6.80 and 6.87 \AA.

Figure~\ref{fig:disp} compares the calculated poles with the reconstructed neutron fits. At $(1/2,0,0)$, the TB2J model gives 123.9 meV, the grouped field model approximately 115 meV, and the inverse-response pole 50.0 meV. The inverse-response bandwidth of 53.2 meV for the site-local interaction is 27\% below 72.5 meV. The field-rotation poles extend to 118.4 meV, 63\% above experiment; the TB2J value 128.2 meV is 77\% above. Across the 64 sampled wavevectors the RMS deviation from the Jeong fit is 19.45 meV for inverse-response poles, 38.67 meV for grouped field poles and 48.18 meV for TB2J. Relative to the 5 K Xu fit these deviations are 19.20, 39.09 and 48.60 meV.

Xu et al.~\cite{xu} report a spectral broadening of $5(2)$ meV at 300 K. The spectral broadening in our calculation is numerical; it does not describe the measured thermal magnon linewidth. At the selected zone-boundary wavevectors the inverse-response poles change by less than 0.10 meV between $4^3$ and $6^3$ meshes.

\section{Additional relativistic results}\label{app:rel}
\begin{table}[t]
\caption{Undoped gradient coefficients for $q=0.02$ \AA$^{-1}$ from the same Hamiltonian. $A$ in meV \AA$^2$ and $\mathcal D$ in meV \AA. The values are per Fe.}\label{tab:grad}
\begin{ruledtabular}\begin{tabular}{rrrrr}
Mesh&$A^M$&$A^B$&$\D^M$&$\D^B$\\\colrule
$4^3$&258.43&599.96&0.8254&0.9602\\
$6^3$&252.54&593.24&0.8963&1.0376\\
$8^3$&252.49&593.18&0.8981&1.0396\\
\end{tabular}\end{ruledtabular}
\end{table}
In the insulating state the inverse-response stiffness decreases from 258.49 to 257.09 meV \AA$^2$ over $q=0.01$--0.08 \AA$^{-1}$ on the $4^3$ mesh, and the chiral coefficient from 0.826 to 0.819 meV \AA. Table~\ref{tab:grad} shows the electronic-mesh convergence at $q=0.02$ \AA$^{-1}$. The change between the $6^3$ and $8^3$ meshes is less than 0.2\% for both inverse-response coefficients. The inverse-response stiffness is only 42.6\% of the field-rotation value, whereas the chiral coefficient is 86.4\%. Without SOC, the chiral coefficient vanishes within $7\times10^{-10}$ meV \AA, which checks the numerical implementation. The sum over the 52 directed bonds gives $q_0^M\simeq0.00329$ \AA$^{-1}$ for the reconstructed Cartesian tensor, close to the direct $4^3$ result $0.00319$ \AA$^{-1}$; the direct calculation avoids the real-space truncation.

The effective DMI terms in the fits of Jeong and Matsuda, 0.107 and 0.1623(22) meV, respectively, act along a selected face-diagonal direction \cite{jeong12,matsuda}. They should not be compared directly with individual NN DMI vector norms from the inverse response. In an ideal cubic NN--NNN model with a single directed face-diagonal chiral bond per Fe, the continuum coefficients are $A=s^2(j_1-4j_2)a^2$ and $\D=s^2D\sqrt2a$, if the fitted spin length is also used for the classical energy. With $a=3.96$ \AA, the two fitted sets give $(A,\D)\simeq(519,5.24)$ and $(351,3.82)$ in meV \AA$^2$ and meV \AA, respectively. These are conditional model conversions, not independent measurements of continuum energy derivatives. The second fit includes anisotropy, which changes the pitch relative to the circular model.

Neutron scattering resolves modes near 1.10 and 2.5 meV and gives an easy-axis single-ion coefficient $k=0.0068(7)$ meV multiplying $(S^{[111]})^2$ in the fitted Hamiltonian \cite{matsuda}. Later measurements resolve the temperature dependence of the low-energy modes \cite{jeong14}. Terahertz spectroscopy in fields along [001] finds a transition from the cycloid to a homogeneous canted state near 18.8 T; a model with two DMI contributions and easy-axis anisotropy accounts for its main spectral features \cite{nagel}.

The mean maximum difference of the NN diagonal tensor elements obtained from two reference orientations is 0.0258 meV. For the first NNN isotropic interaction the SRA changes the result from $-0.3062$ to $-0.2747$ meV. Fixing longitudinal Fe components changes the calculated gradient coefficients by at most 0.31 meV \AA$^2$ and 0.015 meV \AA\ for the sampled dopings in the bare response. These comparisons do not fix the effective interacting kernel.

\subsection{Zone-center rotational response}
For the field-rotation calculation the orbital basis is partitioned into two groups according to the sign of the associated Fe exchange field, as in the nonrelativistic grouped response. Each group includes the corresponding ligand orbitals. Let $P_g$ be the orbital projector onto group $g$ and $B_g=(P_g B+B P_g)/2$ its signed exchange operator. The Hamiltonian at $\q=0$ is
\begin{equation}
H=H_{\rm scalar}+H_{\rm SO}+\sum_{g=1,2}B_g\,\bm\sigma\cdot\mathbf n_g,
\end{equation}
where $\mathbf n_g$ is the unit vector specifying the orientation of the signed exchange operator: equal $\mathbf n_1$ and $\mathbf n_2$ correspond to the collinear antiferromagnet, not to parallel Fe moments. The SOC operator remains fixed in the crystal frame. For two transverse angular coordinates of each group, indexed collectively by $a$, the perturbation is $V_a=\partial H/\partial\theta_a$. The frequency-dependent angular response is given by Eq.~(\ref{gapB}),
where $C_{ab}=\langle\partial^2 H/(\partial\theta_a\partial\theta_b)\rangle$ and $\Pi$ is the response of the vertices $V_a$, with the denominators and occupation differences of Eq.~(\ref{bubble}). For these fixed-length field rotations $C$ is diagonal, with entries $-\langle B_g\bm\sigma\cdot\mathbf n_g\rangle$ for each of the two directions of group $g$. This term contributes to the static anisotropy and is needed to satisfy the nonrelativistic rotational sum rule. Unlike in the off-site exchange calculation, it cannot be omitted.

We evaluate the coefficients $\Pi_j$ of $\Pi(z)=\Pi_0+z\Pi_1+z^2\Pi_2+\cdots$ by occupied--empty transition sums. The low-energy field-rotation poles are obtained from
\begin{equation}
\det[H^B-z\Pi_1-z^2\Pi_2]=0,\quad H^B=C-\Pi_0.\label{gapdetB}
\end{equation}
The quadratic expansion is appropriate below the electronic spin-flip continuum in insulating \bfo. We retain only the low-energy roots, since the large roots lie outside the energy range of the expansion. Both frequency terms enter the coupled transverse motion of the two sublattices.

For comparison, the bare Fe response is evaluated in the transverse field frames of the same reference configuration. Write $X_T^0(z)=F_0+zF_1+z^2F_2+\cdots$, and set $L=F_0^{-1}$. The projected moment kernel used to obtain the poles is
\begin{align}
K_T^M(z)&=L-I-z LF_1L\nonumber\\
&\quad+z^2(LF_1LF_1L-LF_2L)+\cdots .\label{gapM}
\end{align}
The site-local $I$ is calibrated separately on each electronic mesh with SOC absent and is then kept fixed when SOC is introduced. No SOC-on Goldstone correction is applied. Equation~(\ref{gapM}) tests the projected kernel of Eq.~(\ref{kernel}); it does not include all the terms of the angular energy derivative for constrained moments in Eq.~(\ref{rot}). The geometric term is unknown at a nonstationary moment reference, and the transverse field frames need not coincide with the moment frames in a relativistic state.

The $4^3$ band-energy difference between polar and canted in-plane reference is 0.02031 meV/Fe. Before canting on the $6^3$ mesh the difference is 0.02071 meV/Fe. The canted $\mathbf u$ reference gives an imaginary in-plane root of magnitude 0.019 meV, while the out-of-plane energy differs by less than 0.001 meV. The small in-plane frequency is not resolved.
\subsection{Metallic chiral response at low temperature}
The direct small-$q$ calculation was also performed on an unshifted $12^3$ mesh at 100 K and on shifted $8^3$ meshes at 100, 50 and 20 K, with fixed exchange splitting and the site-local interaction. Averaging the bare susceptibility before inversion and using a common chemical potential on each full mesh avoids spurious differences from individually filled subsets.

\begin{table}[t]
\caption{Direct coefficients at $q=0.02$ \AA$^{-1}$ and 100 K for the reference Hamiltonian with SOC. $A$ in meV \AA$^2$ and $\mathcal D$ in meV \AA. Shifted $8^3$ uses a half-step shift along all three reciprocal directions. The undoped values are stable; all doped values are finite-$q$, mesh-dependent estimates.}
\label{tab:dense}
\begin{ruledtabular}\begin{tabular}{rrrrr}
&\multicolumn{2}{c}{Unshifted $12^3$}&\multicolumn{2}{c}{Shifted $8^3$}\\
$x$&$A$&$\mathcal D$&$A$&$\mathcal D$\\\colrule
$-$0.20&196.50&1.250&265.55&1.668\\
0&252.49&0.898&252.49&0.898\\
0.05&430.31&$-$1.700&315.17&24.904\\
0.10&38.73&4.389&$-$26.39&10.165\\
0.20&29.89&20.441&754.25&$-$3.522\\
0.40&161.02&8.765&383.77&$-$1.563\\
\end{tabular}\end{ruledtabular}
\end{table}

\begin{figure*}[t]
\includegraphics[width=0.93\textwidth]{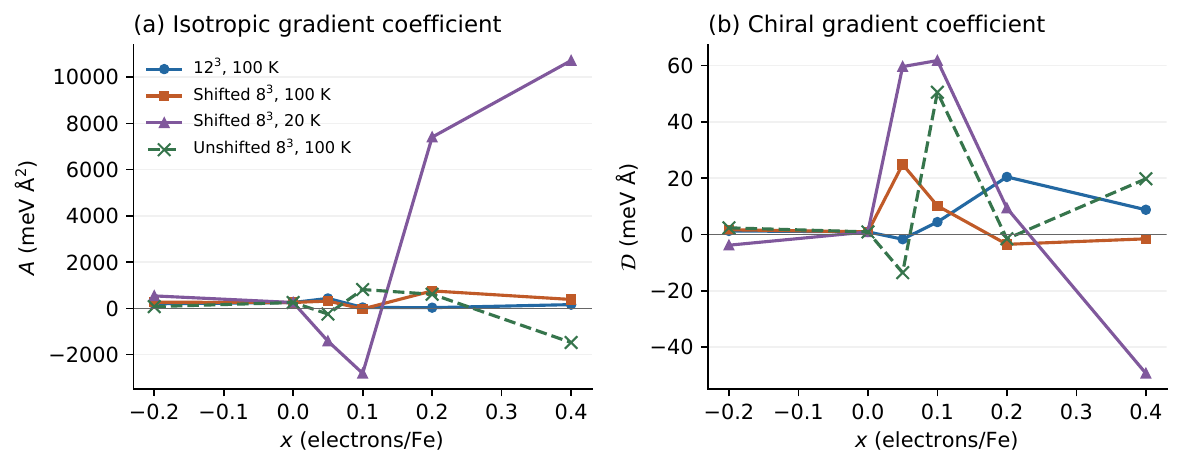}
\caption{Small-$q$ even and odd coefficients of the moment response at fixed exchange field, $q=0.02$ \AA$^{-1}$. Points are calculations on the meshes and at the temperatures indicated; lines connect points and do not represent interpolated physical doping trends. SOC is included.}
\label{fig:dense}
\end{figure*}

The convergence is slow because intraband transitions arise from partially filled bands and the chiral energy is a small difference between two directions of rotation. At $x=0.05$, $\mathcal D$ is $-1.70$ on the unshifted $12^3$ mesh and $+24.90$ meV \AA\ on the shifted $8^3$ mesh. At $x=0.2$, the signs are again opposite. A diagnostic removal of transitions with both energies within 0.15 eV of $\mu$ alters the answer substantially, although this subset accounts for less than 0.4\% of the norm of the $\q=0$ bare susceptibility on the selected $12^3$ mesh. Small errors in the contribution near the Fermi level can therefore dominate $\mathcal D$. At 20 K the shifted $8^3$ results give $A=10715$ meV \AA$^2$ at $x=0.4$ and $-2811$ meV \AA$^2$ at $x=0.1$; these extreme estimates illustrate the unresolved Fermi-surface contribution. Figure~\ref{fig:dense} and Table~\ref{tab:dense} do not establish a sign reversal, negative bulk stiffness or a metallic pitch. Continuous Fermi-surface integration and a sequence of small physical wavevectors are needed.

\subsection{Planar cycloid criterion and the homogeneous anisotropy}
In the simplest planar model with a fixed N\'eel-vector length, the energy density per Fe is
\begin{equation}
 E(\theta)=\frac{A}{2}(\partial_r\theta)^2-\mathcal D\partial_r\theta+K\sin^2\theta .
\label{eq:cycloid}
\end{equation}
Here $K>0$ is the energy cost of the hard direction in the rotation plane. The zero-DMI energy of a $\pi$ wall is $2\sqrt{2AK}$ in meV \AA, while DMI lowers it by $\pi|\mathcal D|$. A periodic planar cycloid becomes favorable when $K<K_{\rm crit}=\pi^2\mathcal D^2/(8A)$. With zero anisotropy the period is $2\pi A/|\mathcal D|$; this quantity remains only an algebraic length if the wall energy is positive.

The field calculation with the Fe--ligand group operators of the homogeneous anisotropy calculation can be compared more directly. At $q=0.01$ \AA$^{-1}$ they give $A=894.6154$ meV \AA$^2$ and $\mathcal D=1.4734$ meV \AA. Relaxing the uniform angular components at this wavevector gives 894.6152 and 1.4734, respectively. Only one nonzero $q$ was completed, so the slope was not extrapolated. Combining these values with the homogeneous easy-plane energy $K=0.02275$ meV/Fe gives $K_{\rm crit}=0.00299$ meV/Fe, much smaller than the hard-direction energy. This restricted planar model therefore does not reproduce the observed cycloid.

\begin{table*}[t]
\caption{Planar continuum tests. $K$ and $K_{\rm crit}$ in meV/Fe, $A$ in meV \AA$^2$, $\mathcal D$ in meV \AA. The no-anisotropy period $\lambda_0$ is in nm. The values of $K$ in the first three rows are from the field-rotation calculation.}
\label{tab:wall}
\begin{ruledtabular}\begin{tabular}{lrrrrrl}
Input&$A$&$\mathcal D$&$K$&$K_{\rm crit}$&$\lambda_0$&Planar cycloid\\\colrule
Fe-only field+field $K$&593.18&1.0396&0.02275&0.00225&358.5&No\\
Site-local inverse+field $K$&252.49&0.8981&0.02275&0.00394&176.6&No\\
Grouped field+field $K$&894.62&1.4734&0.02275&0.00299&381.5&No\\
Matsuda fit conversion&351.00&3.8200&0.02860&0.05129&57.7&Yes\\
\end{tabular}\end{ruledtabular}
\end{table*}

For comparison, the parameters converted from Matsuda's neutron fit, $A=351$, $\mathcal D=3.82$, $K=0.0286$ in the same units, satisfy the planar wall criterion. Solving Eq.~(\ref{eq:cycloid}) for the anharmonic periodic state gives a period of about 619 \AA, rather than the circular value 577 \AA. The continuum dynamical mass is determined using $\hbar v=165$ meV \AA. A harmonic fluctuation calculation about this periodic solution, with Fourier indices $-32\leq j\leq32$, gives the low folded modes listed in Table~\ref{tab:cycloidmodes}. The phase mode vanishes because of continuous translation symmetry. The periodic background folds the branches and changes the gap. The calculation uses the experimental effective parameters; the second DMI term responsible for weak canting, mode intensities, and microscopic lattice pinning are not included.

\begin{table}[t]
\caption{First three folded eigenfrequencies (meV) in each polarization for the planar continuum using the converted Matsuda parameters and $\hbar v=165$ meV \AA. They are model results and not calculated gaps of the cycloid.}
\label{tab:cycloidmodes}
\begin{ruledtabular}\begin{tabular}{lrrr}
Polarization&$j=0$&$j=1$&$j=2$\\\colrule
In plane&0&1.098&2.375\\
Out of plane&2.334&2.711&3.073\\
\end{tabular}\end{ruledtabular}
\end{table}

The homogeneous field-rotation excitation at 2.13 meV, the roots near 14 meV of the site-local moment response, and the folded continuum modes describe different states. The first refers to a homogeneous canted state. The second shows that the site-local interaction determined without SOC does not give the relativistic restoring energy. The third uses experimentally fitted continuum parameters. None is a first-principles excitation gap of the relaxed cycloid.
\section{Separable magnetic model}\label{app:sep}
\subsection{Model and transverse stability}
To calculate energies for changes of the magnitude and direction of the exchange field without repeating the density functional calculation, we use a separable magnetic model built from the nonrelativistic reference Hamiltonian. The spin-dependent matrix is $B=(H_\uparrow-H_\downarrow)/2$. All orbitals are assigned to one of the two Fe--ligand groups, with projectors $P_g$. The signed group operators are $B_g=\{P_g,B\}/2$. The electronic Hamiltonian and free energy per primitive cell are
\begin{align}
 H(\{\mathbf a_g\}) &= H_{\rm scalar}+\sum_{g=1}^2 B_g\bm\sigma\cdot\mathbf a_g,\nonumber\\
 F(\{\mathbf a_g\},N,T_e) &= F_{\rm el}(H,N,T_e)+\frac{C_0}{2}\sum_g |\mathbf a_g|^2.\label{eq:model}
\end{align}
The group amplitudes $\mathbf a_g$ are dimensionless. The antiferromagnetic sign is included in $B_g$; parallel $\mathbf a_g$ therefore correspond to antiparallel Fe moments. The scalar potential and lattice are fixed. The electronic free energy $F_{\rm el}$ includes Fermi--Dirac entropy, with $N=98+2x$ electrons per cell. The coefficient $C_0$ is set by stationarity of the undoped AFM at equal unit amplitudes:
\[
 C_0=-\frac12\left.\frac{\partial F_{\rm el}(\alpha,\alpha)}{\partial\alpha}\right|_{\alpha=1}
 \simeq 17.099\;\mathrm{eV}.
\]
The insulating occupations are practically unchanged between 300 K and lower temperatures, and one value of $C_0$ is used. The charge density, the scalar potential and the atomic positions do not relax in this model.

\subsubsection{Homogeneous configurations}
For each fixed relative angle of the group fields we minimize $F$ with respect to their common amplitude $\alpha$. Angles of $0^\circ$, $90^\circ$ and $180^\circ$ are measured from AFM, with the last corresponding to FM. The ground-state comparison is restricted to these homogeneous, equal-amplitude states. Table~\ref{tab:relaxed} gives the low-temperature results; the $6^3$ calculations test the AFM and FM endpoints at 100 K.

\begin{table*}[t]
\caption{Common-amplitude relaxation in Eq.~(\ref{eq:model}), $4^3$ mesh, $T_e=20$ K. Energies are relative to the AFM and are per Fe. The Fe moment is the mean absolute spin population.}
\label{tab:relaxed}
\begin{ruledtabular}\begin{tabular}{rrrrr}
$x$&$\alpha_{\rm AFM}$&$M_{\rm AFM}$ ($\mub$)&$E_{90}-E_{\rm AFM}$ (meV)&$E_{\rm FM}-E_{\rm AFM}$ (meV)\\\colrule
$-$0.20&0.99708&4.13259&121.19&209.87\\
0&1.00000&4.14305&149.56&340.67\\
0.05&0.98934&4.09746&144.18&329.48\\
0.10&0.97762&4.04745&137.13&315.11\\
0.20&0.95318&3.94337&123.25&286.46\\
0.40&0.89937&3.71538&98.88&244.96\\
\end{tabular}\end{ruledtabular}
\end{table*}

\begin{figure*}[t]
\includegraphics[width=0.92\textwidth]{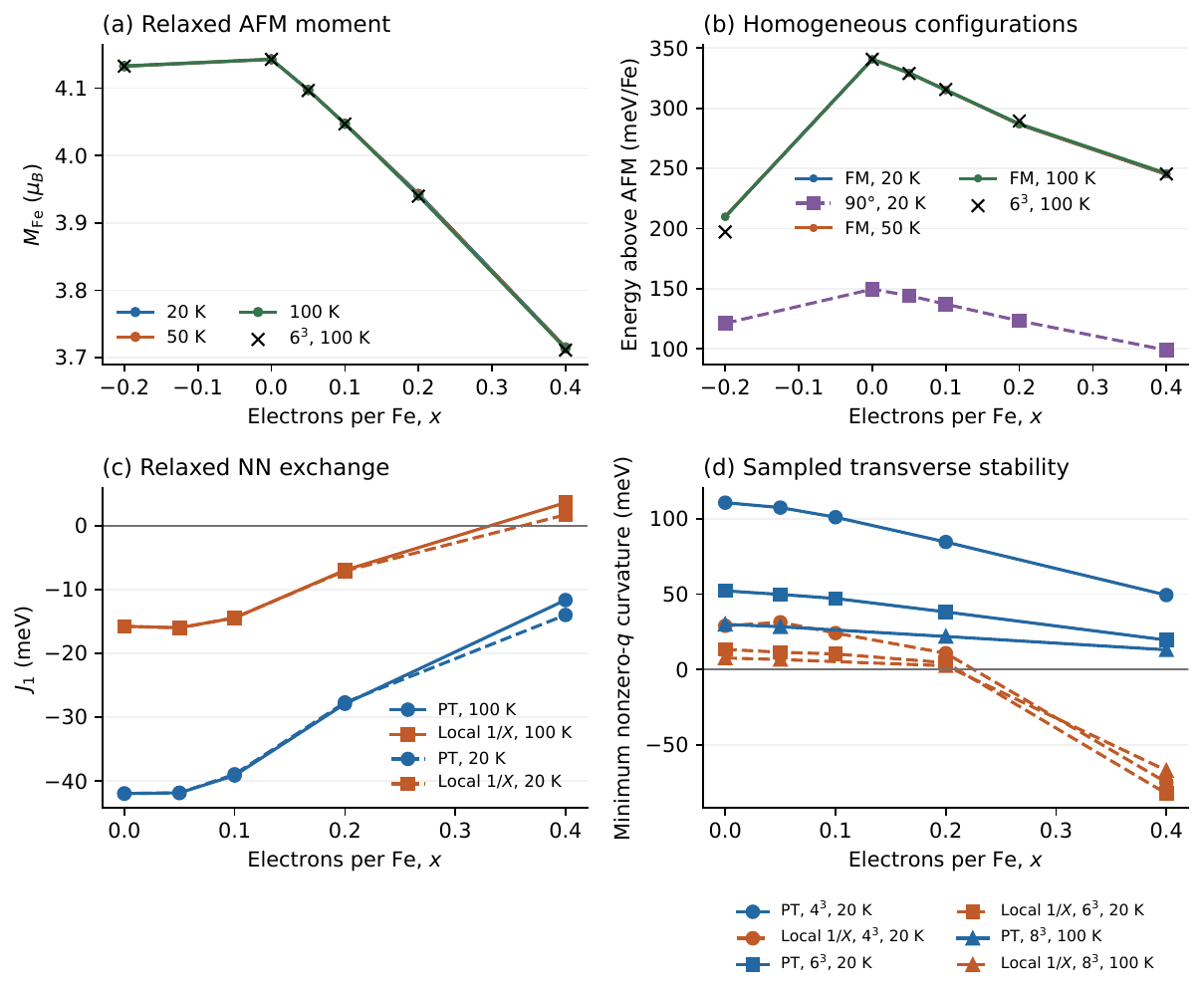}
\caption{Low-temperature nonrelativistic results with a relaxed common field amplitude. (a,b) AFM moment and relative configuration energies. The $4^3$ temperature curves nearly coincide. (c) Nearest-neighbor exchange from field PT and from the site-local inverse response on the full $4^3$ magnetic mesh. (d) Lowest transverse angular restoring energy among sampled nonzero wavevectors; the $4^3$, $6^3$ and $8^3$ sets contain 35, 11 and 5 nonzero representatives, respectively. The minima from different wavevector sets are not a same-$q$ convergence test.}
\label{fig:relaxed}
\end{figure*}

Both signs of doping lower the FM--AFM energy difference. The moment falls considerably less than this energy difference: at $x=0.4$ the exchange-field amplitude is about 0.90 and the moment is still $3.72\,\mub$. Holes at $x=-0.2$ lower the FM--AFM energy difference by 38\% while changing the AFM moment by only $0.0105\,\mub$. The ordering of the three sampled configurations is unchanged at 20, 50 and 100 K. At $x=0.4$ the $6^3$ AFM--FM energy difference at 100 K is 245.44 meV/Fe, close to 245.89 meV/Fe on the $4^3$ mesh. Figure~\ref{fig:relaxed} shows the dependence on doping and temperature. These tests do not exclude nonuniform order or states with different amplitudes on the two Fe groups.

\subsubsection{Rotations with a nonzero wavevector}
We calculated the transverse response throughout the $4^3$ reciprocal mesh at 20 and 100 K and at selected wavevectors on the $6^3$ and $8^3$ meshes. The Fe--ligand group field vertex for an angle is $\alpha[B(\mathbf k)P_g+P_gB(\mathbf k+\q)]\sigma_\perp/2$ (the signed group convention is retained). Its response and independently calculated angular contact term give $H^B(\q)$ as in Eq.~(\ref{pt}). The contact term satisfies the uniform rotation test without an imposed shift. In contrast, the site-local inverse uses a diagonal interaction fixed by the nonrelativistic rotational sum rule, as in Eq.~(\ref{kernel}). It is not the inverse response of Eq.~(\ref{eq:model}).

\begin{table}[t]
\caption{Nearest-neighbor isotropic exchange (meV per bond) after relaxing the common amplitude, $4^3$ mesh. The PT column includes the ligand field groups and hence differs from the Fe-only field rotation in Table~\ref{tab:static}. The columns $J_1^{M,\rm loc}$ use the site-local interaction.}
\label{tab:relaxedJ}
\begin{ruledtabular}\begin{tabular}{rrrrr}
&\multicolumn{2}{c}{20 K}&\multicolumn{2}{c}{100 K}\\
$x$&$J_1^B$&$J_1^{M,\mathrm{loc}}$&$J_1^B$&$J_1^{M,\mathrm{loc}}$\\\colrule
0&$-$41.961&$-$15.755&$-$41.961&$-$15.755\\
0.05&$-$41.872&$-$16.005&$-$41.852&$-$15.979\\
0.10&$-$38.947&$-$14.413&$-$39.134&$-$14.444\\
0.20&$-$27.689&$-$7.077&$-$27.901&$-$6.962\\
0.40&$-$13.981&1.720&$-$11.646&3.622\\
\end{tabular}\end{ruledtabular}
\end{table}

The grouped-field exchange remains antiferromagnetic even at $x=0.4$, while the site-local inverse NN exchange changes sign (Table~\ref{tab:relaxedJ}). In the group-field response all tested transverse modes are stable apart from the symmetry-required zero at $\Gamma$. For example, at $x=0.4$ the lowest sampled nonzero-$q$ curvature is 49.34 meV on $4^3$ at 20 K, 19.52 meV on $6^3$ at 20 K and 13.05 meV on $8^3$ at 100 K. The corresponding local-inverse minima are $-74.93$, $-82.31$ and $-67.00$ meV. A minimum over a discrete set of wavevectors does not establish stability at all $\q$. The opposite signs result from different effective interactions and not from different predictions of the same free energy.

\subsection{Inverse susceptibility of the model}
A rotational sum rule fixes one angular restoring energy, but not the energy of a relative rotation of the two Fe moments. The field response in the preceding section contains all the orbital exchange operators $B_g$, while the local inverse response assigns the magnetic interaction to Fe-site spin populations alone. The difference is important even before doping. We calculated the mixed response between the Fe moment operators and the group magnetic operators to determine the interaction seen by the Fe moments in Eq.~(\ref{eq:model}).

Let $G=X^0_{PP}$ denote the bare Fe transverse spin susceptibility, $P=X^0_{PW}$ the mixed susceptibility to the transverse group operators $W_g=B_g\sigma_\perp$, and $X^0_{WW}$ the corresponding group susceptibility. Here the matrix $P$ denotes a mixed response, not an orbital projector $P_g$. With the common amplitude $\alpha$, the small-angle curvature gives
\begin{align}
 D(\q)&=H^B(\q)/\alpha^2=C_{\rm ang}/\alpha^2-X^0_{WW}(\q),\\
 {X_{PP}(\q)}&={G(\q)+P(\q)D^{-1}(\q)P^\dagger(\q)},\label{eq:consistent}
\end{align}
where $C_{\rm ang}$ is the diagonal angular contact term. The group contact divided by $\alpha^2$ is the interaction inverse for transverse components. It differs slightly from $C_0$ because the two group amplitudes were not separately stationary; the fixed-length angular derivative removes the corresponding small radial gradient. The response in Eq.~(\ref{eq:consistent}) uses that angular constraint. At $\Gamma$ one projects out the common rotation in the inverse or takes the limit of a small pinning field; neither prescription removes a physical optical canting curvature. With $M=\operatorname{diag}(m_1,m_2)$ in signed angular coordinates the restoring matrix is
\[
 H^{M,\mathrm{cons}}=M X_{PP}^{-1}M .
\]
All comparisons below use a common angle normalization, so their entries are angular second derivatives, not magnon energies.

\begin{figure*}[t]
\includegraphics[width=0.99\textwidth]{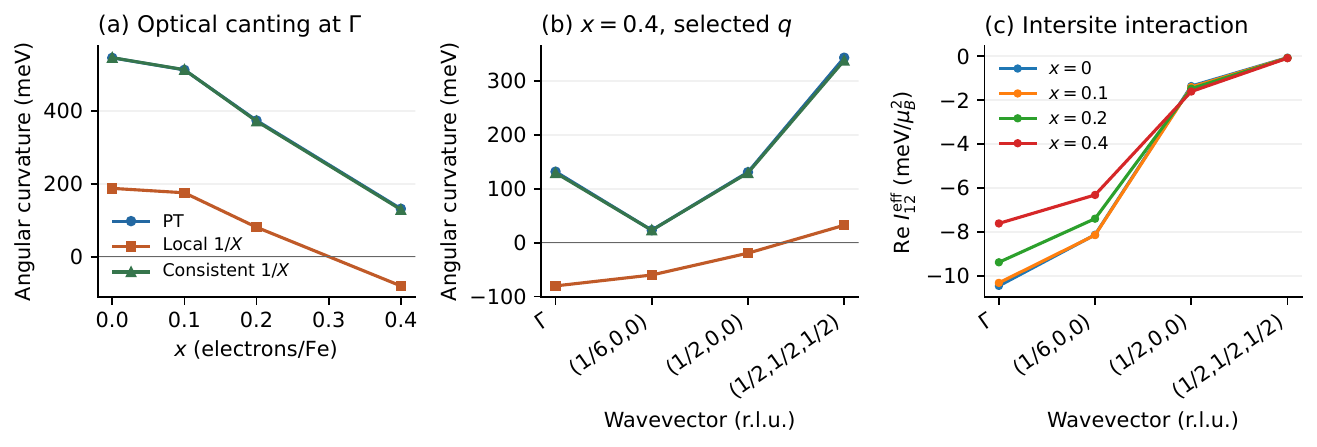}
\caption{Transverse restoring energies and effective interaction at $100$ K on the $6^3$ mesh. (a) The optical canting mode at $\Gamma$. (b) At $x=0.4$, the optical curvature at $\Gamma$ and the lower curvature at three nonzero wavevectors. (c) Real part of the off-diagonal effective interaction in the stated projected Fe basis. The PT and consistent inverse response almost overlap. The wavevectors are discrete rhombohedral reciprocal coordinates.}
\label{fig:consistent}
\end{figure*}

\begin{table}[t]
\caption{Optical canting curvature at $\Gamma$ (meV per normalized squared angle), $6^3$, $100$ K. The common rotation has zero curvature. The negative optical mode at $x=0.4$ occurs only for the site-local interaction.}
\label{tab:consistent}
\begin{ruledtabular}\begin{tabular}{rrrr}
$x$&Field PT&Local $1/X$&Consistent $1/X$\\\colrule
0&546.09&187.68&546.52\\
0.10&513.12&175.53&513.43\\
0.20&374.04&80.90&372.08\\
0.40&131.69&$-$80.15&129.45\\
\end{tabular}\end{ruledtabular}
\end{table}
The results agree closely once the response includes the same group interaction as the field rotations (Table~\ref{tab:consistent} and Fig.~\ref{fig:consistent}). At $x=0.4$, the curvatures at $(1/6,0,0)$, $(1/2,0,0)$ and $(1/2,1/2,1/2)$ are 23.06, 129.47 and 337.85 meV from the consistent inverse, compared with 23.12, 130.75 and 343.02 meV from PT. For the site-local inverse they are $-59.94$, $-19.44$ and $32.34$ meV. The agreement extends to the 20 K tests at $x=0$, 0.1 and 0.2.

\subsubsection{Effective interaction of the Fe moments}
The effective interaction in the Fe subspace is
\begin{equation}
 I_{\rm eff}(\q)=G^{-1}(\q)-X_{PP}^{-1}(\q).\label{eq:ieff}
\end{equation}
It is wavevector dependent and has intersite components, although the interaction is expressed through two group fields. For example, the $6^3$, 100 K undoped result at $\Gamma$ gives an average diagonal element of 891.785 and an intersite element of $-10.453$ meV/$\mub^2$, compared with 902.238 meV/$\mub^2$ in the local model. Its real intersite element decreases in magnitude from $-10.453$ at $\Gamma$ to $-8.126$, $-1.361$ and $-0.067$ meV/$\mub^2$ at the three nonzero wavevectors in Fig.~\ref{fig:consistent}. At $x=0.4$ the corresponding $\Gamma$ values are 897.786 and $-7.610$ meV/$\mub^2$; the site-local interaction is 905.396 meV/$\mub^2$.

Although the magnitude of the intersite component is only about one percent of the local interaction, the correction to the angular curvature is large. Both the diagonal and off-diagonal changes preserve the common zero mode; for nearly equal moments the optical correction is approximately $2M_{\rm Fe}^2|I_{12}^{\rm eff}|$. At $x=0.4$ this is about 210 meV, enough to change the sign of the optical curvature. The result for relative rotations therefore depends on whether this intersite part is included.

The rigid rotation of the group fields is an assumption of this model. Its agreement with total energies is discussed in Sec.~\ref{sec:etot}.

\subsection{Longitudinal stability and spin--charge coupling}
The common-amplitude minimization can hide a state with different magnitudes on the two Fe sublattices. The longitudinal response must include fluctuations both of the field amplitude and of the charge. This section considers collinear AFM states of Eq.~(\ref{eq:model}) without SOC. Let $b_g=B_g\sigma_z$ be longitudinal group vertices and $n_g=P_g$ the two group number operators. All group charges can vary, but at $\Gamma$ the total electron number is fixed. If $L=X^0_{bb}$, $C_n=X^0_{nn}$ and $B_n=X^0_{bn}$ denote the bare group responses in this ensemble, the unscreened amplitude Hessian is
\[
 H_L(0)=C_0 1-L .
\]
The large $L$ in doped states reflects partly occupied Fe-derived bands: a local exchange splitting shifts their energies, causing electrons to move between groups and changing their spin polarization. To separate charge transfer from spin polarization at fixed charge, add a group-charge penalty $U_c\sum_g |\delta n_g|^2/2$ to the model. This penalty differs from the Hubbard $U$ and from the Hartree and exchange-correlation kernel. Eliminating the charge response yields
\begin{equation}
 H_L(U_c)=C_0 1-L+B_n(U_c^{-1}1+C_n)^{-1}B_n^\dagger.\label{eq:screen}
\end{equation}
The last term is positive semidefinite for stable bare charge response and $U_c\ge0$. The $U_c=0$ limit is unscreened; the $U_c\to\infty$ limit fixes the two group charges, with the inverse restricted to charge variations allowed by total-number conservation. For example, at $\Gamma$ the correction to $L$ imposed by fixed total number before applying Eq.~(\ref{eq:screen}) is $L\mapsto L-(B_n\mathbf 1)(B_n\mathbf 1)^\dagger/(\mathbf 1^T C_n\mathbf 1)$, where $\mathbf 1=(1,1)^T$, with corresponding corrections to $B_n$ and $C_n$ when the denominator is nonzero. At nonzero $\q$ a local charge penalty is used without separately imposing zero charge at each wavevector.

\subsubsection{Equal and unequal amplitudes}
\begin{figure*}[t]
\includegraphics[width=0.92\textwidth]{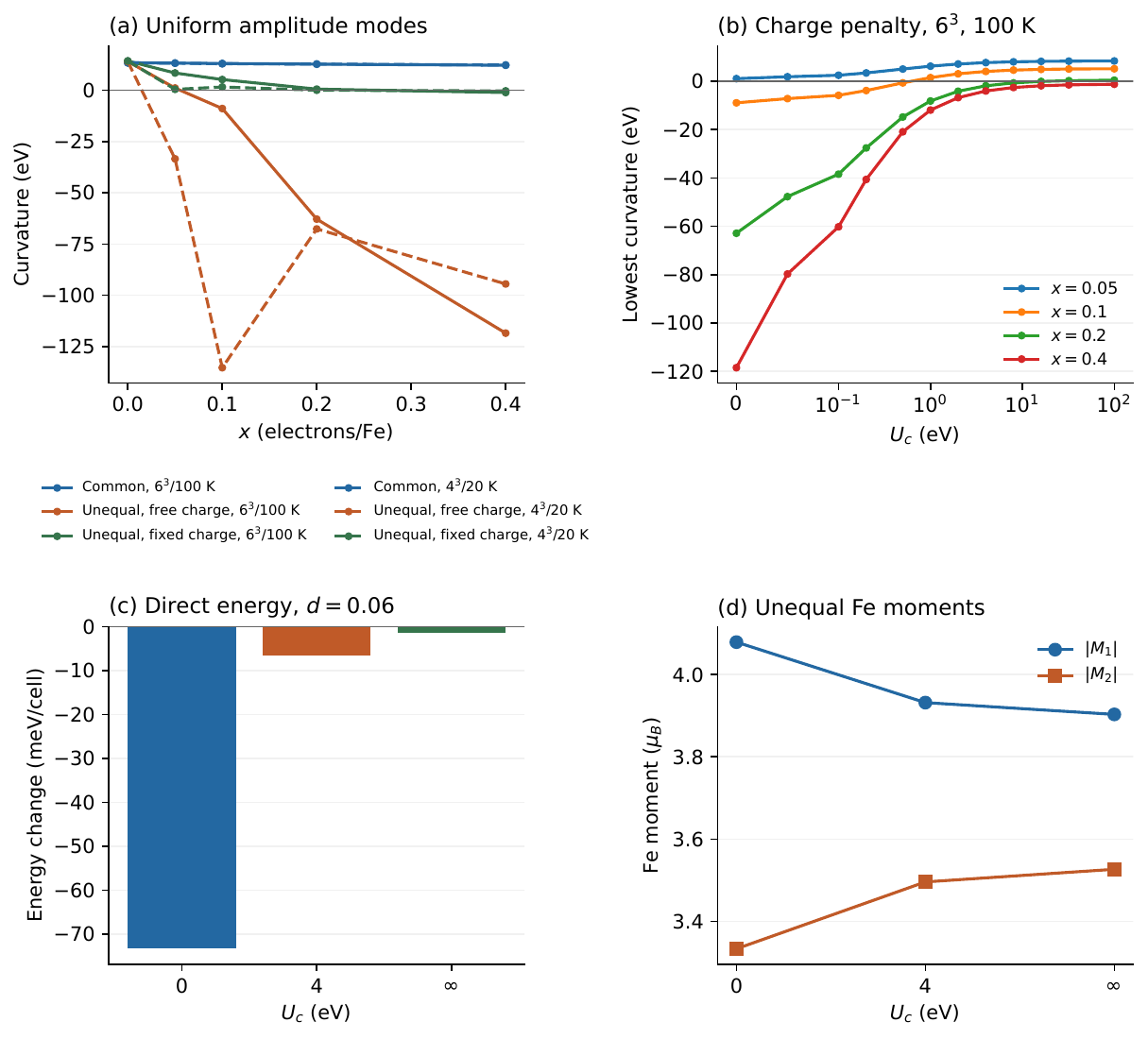}
\caption{Longitudinal restoring energies. (a) Uniform common and unequal field-amplitude modes at fixed total charge and with fixed group charges. (b) Lowest uniform curvature with a group-charge penalty $U_c$; curves connect sampled penalty values. (c,d) Direct energy and Fe moment magnitudes of unequal-amplitude trial states at $x=0.4$, $4^3$, 20 K, with the common AFM amplitude fixed at 0.899374 and $a_- = 0.06$. The states in (c,d) are not independently optimized.}
\label{fig:spincharge}
\end{figure*}

The two uniform coordinates are $a_+=(a_1+a_2)/\sqrt2$ and $a_-=(a_1-a_2)/\sqrt2$. The common mode $a_+$ changes both moment magnitudes together; the unequal mode $a_-$ transfers spin polarization between groups. Their off-diagonal mixing at $\Gamma$ is small for the reference states considered here. Table~\ref{tab:amp} separates their curvatures, and Fig.~\ref{fig:spincharge} compares the charge constraints. A positive $H_L$ gives a restoring force for an amplitude fluctuation. A negative eigenvalue is an instability of the specified model and reference, not a frequency.

\begin{table*}[t]
\caption{Uniform amplitude curvatures at fixed total electron count, in eV per squared dimensionless amplitude. The columns give $a_+$ and $a_-$ with freely responding group charges, and $a_-$ with both group charges fixed. These are directional curvatures, not necessarily the two eigenvalues in the presence of mixing. $U_c^*$ is the minimum positive diagnostic charge penalty making the uniform Hessian nonnegative on the $6^3$ mesh.}
\label{tab:amp}
\begin{ruledtabular}\begin{tabular}{rrrrrrrr}
&\multicolumn{3}{c}{$6^3$, 100 K}&\multicolumn{3}{c}{$4^3$, 20 K}&\\
$x$&Common&Unequal&Fixed&Common&Unequal&Fixed&$U_c^*$ (eV)\\\colrule
0&13.334&13.953&14.204&13.334&13.954&14.204&0\\
0.05&13.163&1.028&8.354&13.162&$-$33.477&0.391&0\\
0.10&13.003&$-$8.960&5.161&12.840&$-$135.275&1.534&0.620\\
0.20&12.647&$-$62.865&0.496&12.721&$-$67.646&$-$0.038&20.188\\
0.40&12.125&$-$118.434&$-$1.172&12.246&$-$94.466&$-$0.366&$\infty$\\
\end{tabular}\end{ruledtabular}
\end{table*}

The common amplitude remains stiff throughout the calculated doping range. At $x=0.4$ the unequal-amplitude curvature is $-118.43$ eV on $6^3$ at 100 K. Fixing the two group charges raises it to $-1.17$ eV, removing nearly all the negative contribution. On $4^3$ at 20 K the corresponding change is from $-94.47$ to $-0.366$ eV. The enhanced longitudinal response is thus predominantly associated with intergroup charge transfer. The two calculations have different electronic meshes as well as temperatures, so their quantitative difference cannot be attributed to temperature alone.

For moderate electron doping a finite $U_c$ can make the uniform mode stable in the $6^3$, 100 K model: the required values are approximately 0.62 eV at $x=0.1$ and 20.19 eV at $x=0.2$. At $x=0.4$ even fixing the group charges leaves a negative curvature. At selected nonzero wavevectors negative longitudinal curvatures can also remain with fixed group charges; the uniform threshold is not a phase boundary. For instance, the minimum sampled fixed-group-charge amplitude eigenvalue at $x=0.4$ is about $-9.24$ eV at $4^3$, 20 K and $-5.75$ eV at $6^3$, 100 K. The magnitude and position of the remaining instability require denser metallic integration and a more complete charge interaction.

\subsubsection{Direct energies}
The negative curvature was checked by direct diagonalization at fixed electron count. Define
\[
 a_1=\alpha+d/\sqrt2,\qquad a_2=\alpha-d/\sqrt2 ,
\]
with $d=a_-$ and mean amplitude $\alpha$ held at the relaxed symmetric AFM value. For $6^3$, 100 K, a central energy difference of step $d=0.0005$ gives 13.953, $-62.834$ and $-118.414$ eV at $x=0$, 0.2 and 0.4, respectively, compared with linear-response curvatures 13.953, $-62.865$ and $-118.434$ eV. These are canonical free-energy curvatures per two-Fe cell, in the same $d$ coordinate.

For the fixed-group-charge calculation introduce $Q=(P_1-P_2)/\sqrt2$ and a conjugate scalar potential $vQ$. With $n_0$ the reference expectation of $Q$, choose $v$ such that
\[
 \langle Q\rangle-n_0=v/U_c .
\]
The charge-penalized energy is obtained from
\begin{equation}
 F_{\rm pen}(\alpha,d)=F(\alpha,d;v)-v n_0-\frac{v^2}{2U_c}.\label{eq:pen}
\end{equation}
For $U_c\to\infty$ the group charge difference is fixed. Direct energies at $x=0.4$, 20 K with $d=\pm0.001$ and fixed group charges are $-0.00148944$ and $+0.00111934$ meV relative to the reference. Their central second derivative is $-0.3701$ eV, in agreement with $-0.3658$ eV from Eq.~(\ref{eq:screen}). An unequal first derivative is allowed because only the common amplitude, not each group amplitude separately, was optimized at the reference. The second derivative removes this linear term.

\begin{table}[t]
\caption{Direct unequal-amplitude trials, $x=0.4$, $4^3$, 20 K. $d=0.06$, $\alpha=0.899374$; $\Delta F$ is per two-Fe cell, $\Delta Q$ is the normalized group charge difference relative to the symmetric reference. $M_1,M_2$ are signed Fe spin populations.}
\label{tab:direct}
\begin{ruledtabular}\begin{tabular}{rrrrrr}
$U_c$ (eV)&$v$ (eV)&$\Delta F$ (meV)&$\Delta Q$ ($e$)&$M_1$ ($\mub$)&$M_2$ ($\mub$)\\\colrule
0&0&$-$73.156&$-$0.52547&4.07914&$-$3.33316\\
4&$-$0.19898&$-$6.457&$-$0.04974&3.93199&$-$3.49588\\
$\infty$&$-$0.20356&$-$1.406&$\simeq0$&3.90332&$-$3.52660\\
\end{tabular}\end{ruledtabular}
\end{table}

At $d=0.06$, the unscreened trial state gains 73.16 meV per cell, while fixing group charges leaves only 1.41 meV (Table~\ref{tab:direct}). Charge constraint removes about 98\% of this energy gain. The Fe moments do not become equal when group charge transfer is suppressed: the trial values are 3.90 and $-3.53\,\mub$. This residual change is a redistribution of spin polarization within the fixed group occupations. Some orbital occupations within each group can still respond. The residual negative curvature does not establish an equilibrium disproportionated phase; both amplitudes and the charge density have not been relaxed independently. The self-consistent calculation of Sec.~\ref{sec:unequal} includes this relaxation and gives unequal moments at $x=0.4$ and equal moments at $x=0.2$.
\section{Exchange at finite carrier concentration and electronic integration}\label{app:dope}
\begin{table*}[t]
\caption{Doping dependence of the five inverse-moment exchange shells without SOC ($6^3$ mesh), in meV with each bond counted once. The carrier concentration is per Fe. The chemical potential is relative to the reference in-gap Fermi energy.}\label{tab:doping}
\begin{ruledtabular}\begin{tabular}{rrrrrrrr}
$x$&$\mu-E_F$ (eV)&$M_{\rm Fe}$ ($\mub$)&$J_{3.93}$&$J_{5.54}$&$J_{5.59}$&$J_{6.80}$&$J_{6.87}$\\\colrule
$-$0.400&$-$1.482&4.129&$-$9.914&$-$0.312&$-$0.562&$-$0.201&$-$0.039\\
$-$0.200&$-$1.425&4.136&$-$13.058&$-$0.160&0.078&0.032&0.358\\
$-$0.100&$-$1.384&4.139&$-$14.575&$-$0.164&0.343&0.125&0.406\\
$-$0.050&$-$1.348&4.141&$-$15.270&$-$0.236&0.398&0.102&0.401\\
$-$0.025&$-$1.319&4.142&$-$15.542&$-$0.272&0.432&0.078&0.390\\
0.000&0.000&4.143&$-$15.761&$-$0.302&0.476&0.056&0.375\\
0.025&0.899&4.125&$-$15.330&$-$0.382&0.446&0.006&0.371\\
0.050&0.925&4.106&$-$14.653&$-$0.450&0.484&$-$0.065&0.367\\
0.100&0.953&4.068&$-$12.809&$-$0.558&0.707&$-$0.222&0.369\\
0.200&0.984&3.989&$-$8.107&$-$0.644&1.489&$-$0.467&0.405\\
0.400&1.018&3.829&1.109&$-$0.385&2.994&$-$0.485&0.494\\
\end{tabular}\end{ruledtabular}
\end{table*}

The nonzero-wavevector inverse-response minimum changes from 0.017 to $-0.049$ meV/$\mub^2$ between $x=0.325$ and 0.350. On the same $4^3$ mesh the spinor calculation with SOC switched off reproduces the collinear bare response to within $4\times10^{-7}\,\mub^2$/eV at common points.

For the doped response up to 160 meV, we expand denominators above 0.6 eV to eighth order in frequency, with relative remainder below $1.1\times10^{-5}$ per high-energy denominator. All low-energy transitions are retained explicitly.
\subsection{SOC scaling and convergence in the doped state}
\begin{figure*}[t]
\includegraphics[width=0.76\textwidth]{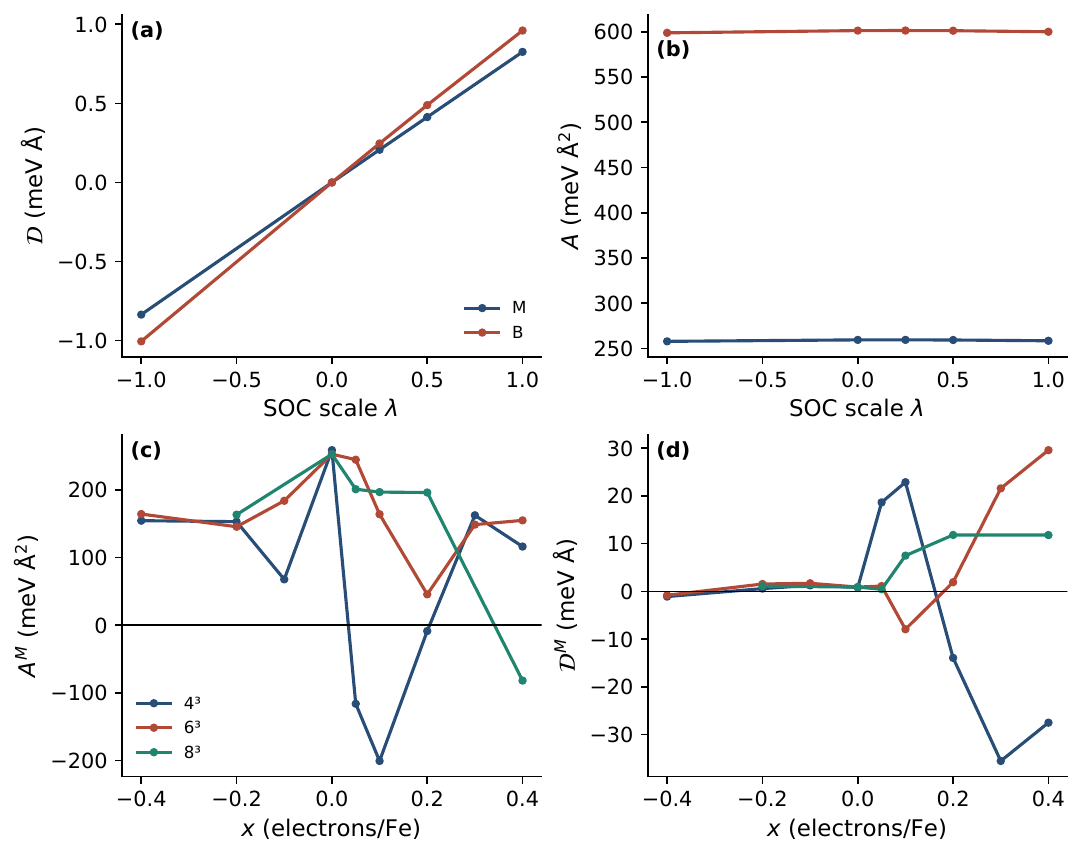}
\caption{(a,b) SOC scaling of the chiral and stiffness coefficients in undoped \bfo\ at $q=0.02$ \AA$^{-1}$ ($4^3$ mesh). (c,d) Electronic mesh dependence of the inverse-response continuum coefficients with physical SOC at several dopings. The metallic small-$q$ coefficients are not converged.}\label{fig:conv}
\end{figure*}
We scale the SOC matrix as $H(\lambda)=H_{\rm scalar}+H_{\rm ex}+\lambda H_{\rm SO}$, retaining the exchange splitting of the reference Hamiltonian. The eigenstates and occupations are recalculated for each $\lambda$. In the insulator, $\D^M$ is approximately $0.826\lambda$ meV \AA\ for $0\leq\lambda\leq1$ on the $4^3$ mesh, whereas the isotropic stiffness changes by less than 0.4\%. Reversing the SOC sign gives $\D^M(-1)=-0.8356$ meV \AA. The insulating chiral response is therefore nearly first order in SOC. At $x=0.1$ the same coarse mesh gives $\D^M=11.70$, 21.50 and 22.87 meV \AA\ at $\lambda=0.25,0.5,1$, respectively. The chemical potential changes by about 70 meV on turning on SOC, larger than $k_BT\simeq25.9$ meV. A calculation with fixed nonrelativistic occupations is therefore questionable near the conduction-band edge, but the nonlinear coefficients themselves are not converged.

\begin{table}[t]
\caption{Electronic integration test for $A^M$ and $\D^M$ (units as in Table~\ref{tab:grad}), SOC on, $q=0.02$ \AA$^{-1}$. Values at nonzero $x$ should not be interpreted as converged gradient coefficients.}\label{tab:mesh}
\begin{ruledtabular}\begin{tabular}{rrrrrrr}
&\multicolumn{3}{c}{$A^M$}&\multicolumn{3}{c}{$\D^M$}\\
$x$&$4^3$&$6^3$&$8^3$&$4^3$&$6^3$&$8^3$\\\colrule
$-$0.20&153&145&163&0.58&1.54&1.10\\
0&258&253&252&0.83&0.90&0.90\\
0.05&$-$116&244&201&18.64&1.11&0.44\\
0.10&$-$201&164&197&22.87&$-$7.94&7.48\\
0.20&$-$9&45&196&$-$13.94&1.92&11.82\\
0.40&116&155&$-$82&$-$27.51&29.58&11.80\\
\end{tabular}\end{ruledtabular}
\end{table}
We combine eight shifted $4^3$ grids into a single $8^3$ grid, determine one chemical potential at the target carrier count and average the bare response matrices before inversion. Table~\ref{tab:mesh} and Fig.~\ref{fig:conv} show that the undoped coefficients are stable, but the metallic coefficients can change sign between meshes. Omitting one shifted grid at a time at the full-mesh chemical potential gives, for example, $\D^M=3.62$--10.51 meV \AA\ at $x=0.1$ and 7.57--15.98 meV \AA\ at $x=0.2$. These ranges measure the sensitivity to the omitted points, not statistical uncertainty. At $x=0.4$ even the sign of $A^M$ remains uncertain. The reversal of handedness and the short cycloid periods suggested by the truncated real-space sum are therefore not established. Both the electronic mesh and the magnetic reciprocal-space mesh require further refinement.

\subsection{Electronic temperature dependence}
We calculate the static response at 100, 50 and 20 K in addition to $T_e=300$ K, keeping the Hamiltonian fixed and determining the chemical potential at fixed carrier concentration for each temperature. Only the electronic occupations change; thermal spin disorder is absent. In the insulator the gap is much larger than $k_BT_e$ and the static response is unchanged over this interval. On the $8^3$ electronic mesh, $A^M=252.49$ meV \AA$^2$ and $\D^M=0.8981$ meV \AA\ are independent of $T_e$ to the displayed precision.

\begin{figure*}[t]
\includegraphics[width=0.78\textwidth]{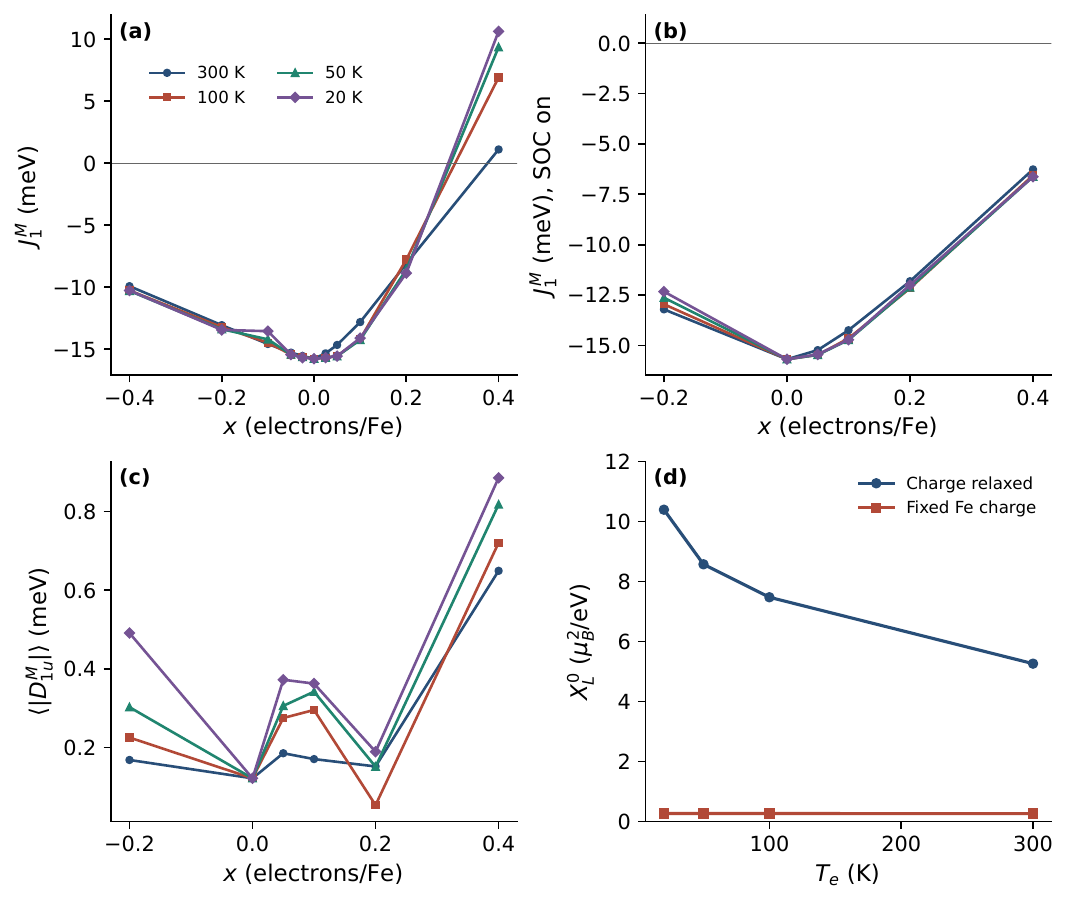}
\caption{Electronic temperature dependence at fixed carrier concentration. (a) NN exchange from the inverse response without SOC ($6^3$ electronic and magnetic meshes). (b) NN transverse exchange and (c) mean magnitude of the NN DMI component along $\mathbf u$, with SOC ($4^3$ electronic and magnetic meshes). (d) Bare longitudinal susceptibility eigenvalue at $\Gamma$ at $x=0.4$, with relaxed and fixed projected Fe charge ($6^3$ mesh, without SOC). The colored curves connect calculated points. The low-temperature metallic results are not converged with respect to Brillouin-zone integration.}\label{fig:temperature}
\end{figure*}
Figure~\ref{fig:temperature}(a) shows that lowering $T_e$ increases the magnitude of the antiferromagnetic NN interaction without SOC at small electron concentrations. At $x=0.05$, $J_1^M$ changes from $-14.65$ to $-15.55$ meV between 300 and 20 K; at $x=0.4$ it changes from $+1.11$ to $+10.63$ meV. In the SOC-on calculation, on the smaller $4^3$ mesh, the exchange at $x=0.4$ stays antiferromagnetic ($-6.26$ and $-6.62$ meV at 300 and 20 K). The difference between these two calculations cannot be attributed solely to SOC because the metallic electronic and magnetic meshes differ. The projected NN DMI increases from 0.170 to 0.362 meV at $x=0.1$ and from 0.649 to 0.886 meV at $x=0.4$ on this SOC-on mesh. The projected DMI changes more strongly, in relative terms, than the NN transverse exchange.

At $x=0.4$ the largest charge-relaxed bare Fe longitudinal eigenvalue increases from 5.262 to 10.392 $\mub^2$/eV between 300 and 20 K, whereas the fixed-charge value changes only from 0.264 to 0.266 $\mub^2$/eV [Fig.~\ref{fig:temperature}(d)]. The Fe moment changes from 3.829 to $3.834\,\mub$. At fixed exchange field, sharpening the occupations at low $T_e$ enhances the charge contribution to the longitudinal response without appreciably changing the moment.

The low-temperature long-wavelength coefficients are more sensitive to electronic integration than the shell averages. At $x=0.05$ and 100 K the $4^3$ and $8^3$ calculations give chiral coefficients of opposite signs, 71.76 and $-13.59$ meV \AA. At $x=0.1$ the $8^3$ value increases from 7.48 meV \AA\ at 300 K to 68.80 meV \AA\ at 20 K. The calculated stiffness also depends strongly on the electronic temperature and mesh. To quantify the sampling of states near the Fermi energy, define $w_{\kvec}=\sum_n[-\partial f(\epsilon_{n\kvec})/\partial\epsilon_{n\kvec}]$ and the effective count $N_{\rm eff}=(\sum_{\kvec}w_{\kvec})^2/\sum_{\kvec}w_{\kvec}^2$. At $x=0.05$ the count falls from 165 to 68, 36 and 18 on the 512-point mesh at 300, 100, 50 and 20 K, respectively. Lowering $T_e$ on this mesh does not establish the metallic chiral interaction, an instability or a cycloid period. The measured low-temperature changes in the cycloid and spin-wave spectrum \cite{sosnowska11,xu,jeong14} include thermal magnetic and structural effects absent here.

\subsection{Contour integration in the doped system}
We repeat the SOC-on calculation at fixed carrier count using Eq.~\eqref{regocc}, with endpoint displacements of 20 and 5 meV. At the tested $\Gamma$ points the contour susceptibility differs from the spectral sum with matching regularized occupations by at most $2.1\times10^{-9}\,\mub^2$/eV. With the initial single-endpoint, coarser integration the maximum error is of order $10^{-4}\,\mub^2$/eV, and the long occupation tails also change the distribution of occupied states.

\begin{figure*}[t]
\includegraphics[width=0.91\textwidth]{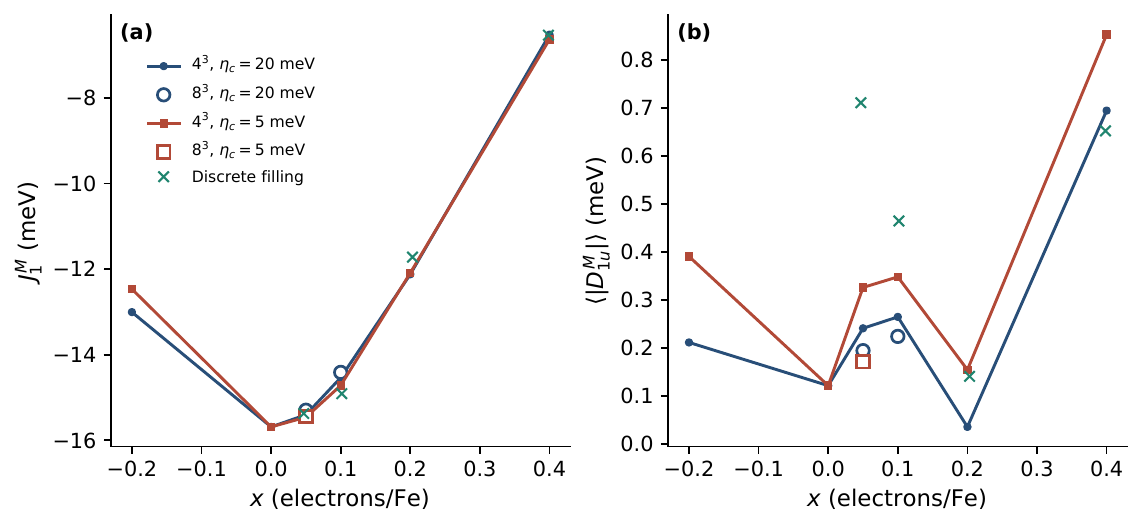}
\caption{Static relativistic inverse-response exchange versus rigid-band doping from complex-energy integration. (a) NN transverse mean. (b) Mean magnitude of the NN DMI component along $\mathbf u$. The lines show the regularized $4^3$ results at endpoint displacements of 20 and 5 meV, together with the insulating $\eta_c=0$ result. Open symbols show the partial $8^3$ results; crosses show discrete step fillings at $\eta_c=0$ and the actual electron counts. Discrete fillings are not the bulk zero-temperature metallic limit.}\label{fig:contourdoping}
\end{figure*}
The antiferromagnetic NN interaction weakens with both electron and hole doping [Fig.~\ref{fig:contourdoping}(a)]. At $x=0.4$, it is $-6.52$ and $-6.63$ meV for the two endpoint displacements, respectively. The corresponding mean projected DMI is 0.694 and 0.853 meV. The relative change in $J_1^M$ is smaller than that in the projected DMI. At $x=0.2$ the projected DMI varies from 0.036 to 0.154 meV when the endpoint displacement is decreased.

\begin{table}[t]
\caption{Selected reciprocal-mesh comparisons of the regularized contour results. Exchange and mean absolute DMI projection are in meV; $\eta_c$ is in meV. The magnetic reciprocal mesh is the same size as the electronic mesh.}\label{tab:contourmesh}
\begin{ruledtabular}\begin{tabular}{rrrrrr}
&&\multicolumn{2}{c}{$J_1^M$}&\multicolumn{2}{c}{$\langle|D_{1u}^M|\rangle$}\\
$x$&$\eta_c$&$4^3$&$8^3$&$4^3$&$8^3$\\\colrule
0.05&20&$-15.404$&$-15.298$&0.241&0.194\\
0.05&5&$-15.461$&$-15.444$&0.326&0.171\\
0.10&20&$-14.537$&$-14.414$&0.265&0.224\\
\end{tabular}\end{ruledtabular}
\end{table}
At $x=0.05$ and $\eta_c=5$ meV the NN transverse mean changes by 0.017 meV between the $4^3$ and $8^3$ meshes, while the mean projected DMI decreases from 0.326 to 0.171 meV (Table~\ref{tab:contourmesh}). Converging the contour quadrature does not remove the dependence on the electronic mesh. The $8^3$ calculations are limited to the concentrations and endpoint displacements in the table, with all five real-space shells evaluated.

We also integrate along a contour ending on the real axis between adjacent sampled eigenvalues. The discrete filling at $x=0.046875$ gives $J_1^M=-15.374$ meV and a mean projected DMI of 0.711 meV. At $x=0.398438$ these are $-6.535$ and 0.652 meV, respectively. The projected DMI at the lower concentration differs substantially from the regularized results in Fig.~\ref{fig:contourdoping}, illustrating the sensitivity to discrete band filling.

An exact integration at fixed finite mesh with no pole at $\mu$ does not give the bulk metallic static response at $T_e=0$. For example, the intraband contribution to the equilibrium $\q=0$ response for nondegenerate bands is
\begin{align}
 X^{0,\mathrm{FS}}_{ab}(0)={}&\frac{1}{\Omega_{\rm BZ}}\sum_n\int_{\rm BZ} d^3k\,
 \delta(\epsilon_{n\kvec}-\mu)\nonumber\\
 &\times\langle n\kvec|V_a|n\kvec\rangle
 \langle n\kvec|V_b|n\kvec\rangle,\label{fs}
\end{align}
where $\Omega_{\rm BZ}$ is the Brillouin-zone volume. In degenerate subspaces the product of projected vertices is traced over the subspace. Equation~\eqref{fs} is the zero-temperature limit of the degenerate divided difference in Eq.~\eqref{bubble}. It is lost if the occupation step is differentiated after fixing a discrete mesh with $\mu$ between eigenvalues. The regularized contour replaces the delta function by the derivative of $\widetilde f_{\eta_c}$ with respect to chemical potential. The equilibrium response at fixed total carrier density can also require removal of the uniform charge response; the magnetic spin response here is to conjugate fields at the reference chemical potential as in Eq.~\eqref{bubble}. The screened spin--charge response is not included here; Appendix~\ref{app:sep} treats screening within the separable model. Tetrahedron integration of band energies and matrix elements can treat the Fermi-surface term and the transitions with small energy differences at finite $\q$ \cite{rath,gilat,bloechl}. To obtain the bulk zero-temperature doped exchange, the Brillouin-zone integration must be converged before taking $\eta_c\to0$.

\section*{Data availability}
The reference electronic-structure matrices are available as the SIESTA BiFeO$_3$ example distributed with TB2J \cite{tb2j}. The accompanying data contain the exchange parameters, susceptibility matrices, total and spiral energies, dispersion fits and additional tests of the electronic integration.


\begin{thebibliography}{99}
\bibitem{JAMES} The JAMES package is available from the authors upon request.
\end{thebibliography}
\end{document}